\documentclass[11pt,a4paper]{article}
\usepackage[T1]{fontenc}\usepackage{lmodern}
\usepackage[margin=25mm]{geometry}
\usepackage{amsmath,amssymb,amsthm,mathtools,booktabs,array,xcolor,hyperref}
\hypersetup{colorlinks=true,linkcolor=blue!45!black,citecolor=blue!45!black,urlcolor=blue!45!black}
\newcommand{\Rord}{\widetilde R}
\newcommand{\C}{\mathbb C}\newcommand{\End}{\operatorname{End}}\newcommand{\str}{\operatorname{str}}\newcommand{\Res}{\operatorname{Res}}\newcommand{\id}{\operatorname{id}}
\numberwithin{equation}{section}
\newtheorem{theorem}{Theorem}[section]
\newtheorem{lem}[theorem]{Lemma}\newtheorem{prop}[theorem]{Proposition}\newtheorem{cor}[theorem]{Corollary}
\theoremstyle{remark}
\title{
Elliptic solutions to the classical and quantum \\
Yang--Baxter equations on $\mathbb C^{2|2}$}
\author{
Kohei Motegi\thanks{Email address: \texttt{kmoteg0@kaiyodai.ac.jp}}\\[2mm]
\small Faculty of Marine Technology,\\
\small Tokyo University of Marine Science and Technology,\\
\small Etchujima 2--1--6, Koto-Ku, Tokyo, 135-8533, Japan
}
\date{\today}
\begin{document}
\maketitle
\begin{abstract}
We present a solution to the graded quantum Yang--Baxter
equation on $\C^{2|2}$ in terms of Jacobi elliptic functions.
We first construct an elliptic classical $r$-matrix
for $\mathfrak{gl}(2|2)$ by decomposing the Casimir tensor
according to the characters of a finite abelian group
generated by automorphisms.
By analogy with the standard trigonometric $R$-matrix,
we make an ansatz for the quantization and construct the quantum
$R$-matrix using the unitarity relation and normalization conditions.
We then prove the quantum Yang--Baxter equation
using the theory of elliptic functions.
The trigonometric degeneration suggests that the quantum
$R$-matrix can be regarded as a higher-rank analogue
of the free-fermion eight-vertex model.

\end{abstract}

\section{Introduction}
The quantum Yang--Baxter equation is a fundamental equation in the theory
of integrable models \cite{Yang,Baxter}. Solutions of this equation are
called $R$-matrices. The early studies of one-dimensional many-body
systems \cite{Yang,McGuire} and the six-vertex model \cite{Lieb}
were followed by the development of the quantum inverse scattering method
and the theory of quantum groups \cite{STF,FRT,Jimbo,Drinfeld}.
Baxter constructed the elliptic eight-vertex model \cite{Baxter}.
Takhtajan and Faddeev developed the algebraic Bethe ansatz for the XYZ
model \cite{TF}. The algebra associated with Baxter's $R$-matrix was
studied by Sklyanin \cite{Sklyanin}, and the algebraic Bethe ansatz was
extended to higher spin eight-vertex models by Takebe
\cite{Takebe92,Takebe95}.
Belavin generalized Baxter's $R$-matrix to higher rank \cite{Belavin}.
Another type of elliptic eight-vertex $R$-matrix is given by the
free-fermion solutions \cite{FH1,FH2,BS,Cliff}.
See also \cite{Krichever,Zabrodin,LOSZ} for algebro-geometric studies
and further constructions of elliptic $R$-matrices.

Elliptic solutions are also known for face models.
Andrews, Baxter and Forrester constructed elliptic
solid-on-solid models \cite{ABF}.
These models were generalized to higher rank and higher
spin \cite{JMO,DJMO,DJKMO}.
Elliptic face models associated with Lie superalgebras
were also constructed \cite{Okado,DM}.
The elliptic vertex and face models led to the theory of elliptic quantum
groups \cite{Felder,TV,JKOS,ER,FV}; see also \cite{Rosengren} for its connection
with elliptic hypergeometric series.
In this paper, we consider vertex models associated with Lie superalgebras.

Belavin and Drinfeld \cite{BD} showed that nondegenerate
solutions of the classical Yang--Baxter equation with spectral
parameters for finite-dimensional complex simple Lie algebras
are, up to equivalence, of rational, trigonometric or elliptic type.
They classified the trigonometric and elliptic solutions
and showed that elliptic solutions exist only for
$\mathfrak{sl}_n$.
For Lie superalgebras, Leites and Serganova \cite{LS}
constructed elliptic classical $r$-matrices of difference
form (depending on the difference of the two spectral parameters)
for $\mathfrak{psl}(n|n)$.
Nazarov \cite{Nazarov} used these solutions to construct
an elliptic classical $r$-matrix for the queer Lie
superalgebra, which depends on both the difference and
the sum of the two spectral parameters.

We construct an elliptic solution of the graded quantum
Yang--Baxter equation on $\C^{2|2}$.
Following the ideas of \cite{BD,LS,Nazarov}, we first construct
an elliptic classical $r$-matrix of difference form for
$\mathfrak{gl}(2|2)$.
We decompose the Casimir tensor according to the characters
of a finite abelian group of automorphisms and introduce
the corresponding elliptic functions.
The residue of the classical $r$-matrix at the origin
is the Casimir tensor for the supertrace form.

We then consider the quantization of the classical $r$-matrix
on $\C^{2|2}$.
The standard trigonometric $R$-matrix for $\mathfrak{sl}_2$
can be written as a sum of a diagonal matrix independent
of the spectral parameter and a scalar multiple of
the classical $r$-matrix.
By analogy with the trigonometric case, we make an ansatz
for the quantum $R$-matrix.
Using a quadratic identity for the classical $r$-matrix,
we construct the diagonal matrix using the unitarity relation
and normalization conditions.
Although the quantum Yang--Baxter equation can in principle
be proved by direct calculation, we use the theory of
elliptic curves in order to explore a more systematic
approach to the construction of elliptic $R$-matrices.

Our classical $r$-matrix takes values in
$\mathfrak{gl}(2|2)\otimes\mathfrak{gl}(2|2)$, rather than
$\mathfrak{psl}(2|2)\otimes\mathfrak{psl}(2|2)$ as in \cite{LS},
and is of difference form, unlike the solution in \cite{Nazarov}.
At the quantum level, Beisert and Koroteev \cite{BK} constructed a
fundamental $R$-matrix for the quantum deformation of the triply
centrally extended $\mathfrak{psl}(2|2)$, and Martins \cite{Martins}
studied the algebraic geometry of its Boltzmann weights.
Our $R$-matrix is of difference form and, in the given bases,
has 40 generically nonzero matrix elements, compared with 36
in \cite[Table~1]{BK}.
For $\eta\ne0$, it is not equivalent to the $R$-matrix of
Beisert and Koroteev by parity-preserving local gauge transformations,
as shown in Appendix~\ref{app:trig}.
Nevertheless, a special case of the trigonometric limit of
our $R$-matrix coincides with a limit of the
Beisert--Koroteev $R$-matrix, up to a scalar factor.
Our $R$-matrix also differs from the four-state Belavin
$R$-matrix \cite{Belavin,LOSZ}, which has 64 generically nonzero
matrix elements in its standard basis.

This paper is organized as follows.
In the next section, we introduce the graded Yang--Baxter
equation and the Jacobi elliptic functions, and present
the quantum $R$-matrix on $\C^{2|2}$.
In Section~\ref{sec:classical}, we construct the classical
$r$-matrix using characters of a finite abelian group
and the theory of elliptic curves.
In Section~\ref{sec:proof}, we consider the quantization
of the classical $r$-matrix and prove the graded quantum
Yang--Baxter equation.
In the final section, we give concluding remarks.

\section{The elliptic quantum $R$-matrix on $\C^{2|2}$}\label{sec:main}
\subsection{The graded Yang--Baxter equation}\label{subsec:graded-ybe}
Let $V=\C^{2|2}=V_{\bar0}\oplus V_{\bar1}$ be the
$\mathbb Z_2$-graded vector space with basis
$\{|0\rangle,|1\rangle,|2\rangle,|3\rangle\}$, where
\[
V_{\bar0}=\operatorname{span}\{|0\rangle,|1\rangle\},
\qquad
V_{\bar1}=\operatorname{span}\{|2\rangle,|3\rangle\}.
\]
We denote the parity of $|i\rangle$ by $p_i$, i.e.,
$p_0=p_1=0,\ p_2=p_3=1.$

Let
\[
|i_1,\ldots,i_N\rangle
=|i_1\rangle\otimes\cdots\otimes|i_N\rangle,
\qquad i_1,\ldots,i_N\in\{0,1,2,3\},
\]
be the basis vectors of $V^{\otimes N}$, and
$\langle i_1,\ldots,i_N|$ be the dual basis vectors of
$(V^{\otimes N})^*$, defined by
\[
\langle i_1,\ldots,i_N|j_1,\ldots,j_N\rangle
=\prod_{a=1}^N\delta_{i_a j_a}.
\]

Let $R(z)$ be a meromorphic function of the spectral parameter $z\in\C$
with values in the even part of $\End(V\otimes V)$. We write
\begin{equation}\label{eq:component-convention}
R(z)|i,j\rangle
=\sum_{k,l=0}^{3}[R(z)]_{i,j}^{k,l}|k,l\rangle,
\end{equation}
where the matrix elements are given by
$
[R(z)]_{i,j}^{k,l}
=\langle k,l|R(z)|i,j\rangle.
$
Since $R(z)$ preserves parity, $[R(z)]_{i,j}^{k,l}=0$ unless
$p_i+p_j\equiv p_k+p_l\pmod 2$.

We use the standard convention for the graded tensor product
\begin{equation*}
(A\otimes B)(v\otimes w)=(-1)^{p(B)p(v)}Av\otimes Bw,
\end{equation*}
where $p$ denotes the parity of a homogeneous operator or vector.
Let $\mathsf P_g$ be the graded permutation operator on $V\otimes V$ defined by
\[
\mathsf P_g|i,j\rangle=(-1)^{p_ip_j}|j,i\rangle.
\]
We denote the identity operator on $V$ by $I_V$ and use $I$ for the
identity on other spaces when the space is clear from the context.
For $A\in\End(V\otimes V)$, we write $A_{12}=A$ and
$A_{21}=\mathsf P_g A\mathsf P_g$ on $V\otimes V$.
On $V^{\otimes3}$, let $\mathsf P_{g,ij}$ denote the graded
permutation of the $i$-th and $j$-th tensor factors ($i<j$), so that
\[
 \mathsf P_{g,12}=\mathsf P_g\otimes I_V,\qquad
 \mathsf P_{g,23}=I_V\otimes\mathsf P_g,\qquad
 \mathsf P_{g,13}=\mathsf P_{g,12}\mathsf P_{g,23}\mathsf P_{g,12}.
\]
We define the operators on $V^{\otimes3}$ by
\[
 A_{12}=A\otimes I_V,\qquad A_{23}=I_V\otimes A,\qquad
 A_{13}=\mathsf P_{g,23}A_{12}\mathsf P_{g,23},
\]
and $A_{ji}=\mathsf P_{g,ij}A_{ij}\mathsf P_{g,ij}$ for $i<j$.
In particular, we use this notation for $A=R(z)$.
The graded quantum Yang--Baxter equation is the identity on $V^{\otimes3}$
given by
\begin{equation}\label{eq:YBE-additive}
 R_{12}(z)R_{13}(z+w)R_{23}(w)
 =R_{23}(w)R_{13}(z+w)R_{12}(z).
\end{equation}

For completeness, we record
the action of the operators in terms of \eqref{eq:component-convention}:
\begin{equation}\label{eq:three-factor-action}
\begin{aligned}
R_{12}(z)|i,j,k\rangle&=\sum_{a,b=0}^{3}[R(z)]_{i,j}^{a,b}|a,b,k\rangle,\\
R_{23}(w)|i,j,k\rangle&=\sum_{a,b=0}^{3}[R(w)]_{j,k}^{a,b}|i,a,b\rangle,\\
R_{13}(z+w)|i,j,k\rangle&=\sum_{a,b=0}^{3}(-1)^{p_j(p_k+p_b)}[R(z+w)]_{i,k}^{a,b}|a,j,b\rangle.
\end{aligned}
\end{equation}

\subsection{Jacobi elliptic functions}
Let $t\in\C\setminus\{0,1,-1\}$, and $\operatorname{sn}(z)$,
$\operatorname{cn}(z)$ and $\operatorname{dn}(z)$ be the Jacobi elliptic
functions with parameter $1-t^2$. Namely, we choose the
normalization
\[
 z=\int_0^{\operatorname{sn}(z)}\frac{du}{\sqrt{(1-u^2)(1-(1-t^2)u^2)}}
\]
near $z=0$, where the square root takes the value $1$ at $u=0$.
We take $\operatorname{cn}(0)=\operatorname{dn}(0)=1$.
The fundamental identities are
\begin{equation}\label{eq:jacobi-quadratic}
\begin{aligned}
 \operatorname{sn}^2(z)+\operatorname{cn}^2(z)=1, \
 (1-t^2)\operatorname{sn}^2(z)+\operatorname{dn}^2(z)=1.
\end{aligned}
\end{equation}
The function $\operatorname{sn}(z)$ is odd, while $\operatorname{cn}(z)$
and $\operatorname{dn}(z)$ are even.

Define the following seven meromorphic functions which are used to describe the
matrix elements of the $R$-matrix:
\begin{equation}\label{eq:jacobiweights}
\begin{aligned}
 a(z)&=\frac{2\operatorname{dn}(2z)}
 {\operatorname{sn}(2z)\operatorname{cn}(2z)},&
 b(z)&=\frac{2\operatorname{cn}(2z)}{\operatorname{sn}(2z)},&
 c(z)&=\frac{2}{\operatorname{sn}(2z)},&
 e(z)&=\frac{2\operatorname{dn}(2z)}{\operatorname{sn}(2z)},\\[5pt]
 \ell(z)&=\frac{2t\operatorname{sn}(2z)}{\operatorname{cn}(2z)},&
 m(z)&=-\frac{2\operatorname{dn}(2z)}{\operatorname{cn}(2z)},&
 n(z)&=-\frac{2t}{\operatorname{cn}(2z)}.&&
\end{aligned}
\end{equation}
The functions $a(z),b(z),c(z),e(z),\ell(z)$ are odd, while
$m(z),n(z)$ are even.

It follows from \eqref{eq:jacobi-quadratic} and \eqref{eq:jacobiweights} that
\begin{equation}\label{eq:weight-relations}
\begin{gathered}
 c(z)^2-b(z)^2=4,\qquad e(z)^2-b(z)^2=4t^2,\\[5pt]
 a(z)=\frac{c(z)e(z)}{b(z)},\quad
 \ell(z)=\frac{4t}{b(z)},\quad
 m(z)=-\frac{2e(z)}{b(z)},\quad
 n(z)=-\frac{2tc(z)}{b(z)}.
\end{gathered}
\end{equation}
In particular,
\begin{equation}\label{eq:weight-identities}
\begin{aligned}
 a(z)\ell(z)&=m(z)n(z), \
 a(z)^2+\ell(z)^2-m(z)^2-n(z)^2=b(z)^2.
\end{aligned}
\end{equation}

\subsection{The elliptic quantum $R$-matrix}
Let $t\in\C\setminus\{0,1,-1\}$
and $\eta\in\C$. Define
\begin{equation}\label{eq:roots}
\begin{aligned}
 d_0(\eta,t)=\sqrt{1-2\eta^2(1+t^2)}, \
 d_1(\eta,t)=\sqrt{1+2\eta^2(1-t^2)}, \
 d_2(\eta,t)=\sqrt{1+2\eta^2(t^2-1)}.
\end{aligned}
\end{equation}

Either sign of each square root may be chosen.

We define $R(z)=R(z;\eta,t)\in\End(V\otimes V)$
by the following matrix elements using
\eqref{eq:jacobiweights} and \eqref{eq:roots}:
\begin{align}
 [R(z)]_{0,0}^{0,0}&=d_0(\eta,t)+\eta a(z),&\qquad [R(z)]_{0,1}^{0,1}&=d_0(\eta,t),\notag\\[2pt]
 [R(z)]_{0,2}^{0,2}&=d_1(\eta,t),&\qquad [R(z)]_{0,3}^{0,3}&=d_2(\eta,t),\notag\\[2pt]
 [R(z)]_{1,0}^{1,0}&=d_0(\eta,t),&\qquad [R(z)]_{1,1}^{1,1}&=d_0(\eta,t)+\eta a(z),\notag\\[2pt]
 [R(z)]_{1,2}^{1,2}&=d_2(\eta,t),&\qquad [R(z)]_{1,3}^{1,3}&=d_1(\eta,t),\notag\\[2pt]
 [R(z)]_{2,0}^{2,0}&=d_1(\eta,t),&\qquad [R(z)]_{2,1}^{2,1}&=d_2(\eta,t),\notag\\[2pt]
 [R(z)]_{2,2}^{2,2}&=d_0(\eta,t)-\eta a(z),&\qquad [R(z)]_{2,3}^{2,3}&=d_0(\eta,t),\notag\\[2pt]
 [R(z)]_{3,0}^{3,0}&=d_2(\eta,t),&\qquad [R(z)]_{3,1}^{3,1}&=d_1(\eta,t),\notag\\[2pt]
 [R(z)]_{3,2}^{3,2}&=d_0(\eta,t),&\qquad [R(z)]_{3,3}^{3,3}&=d_0(\eta,t)-\eta a(z).\label{eq:diagonalentries}\\[8pt]
 [R(z)]_{0,1}^{1,0}&=\eta b(z),&\qquad [R(z)]_{1,0}^{0,1}&=\eta b(z),\notag\\[2pt]
 [R(z)]_{2,3}^{3,2}&=-\eta b(z),&\qquad [R(z)]_{3,2}^{2,3}&=-\eta b(z),\notag\\[2pt]
 [R(z)]_{0,2}^{2,0}&=\eta c(z),&\qquad [R(z)]_{2,0}^{0,2}&=\eta c(z),\notag\\[2pt]
 [R(z)]_{1,3}^{3,1}&=\eta c(z),&\qquad [R(z)]_{3,1}^{1,3}&=\eta c(z),\notag\\[2pt]
 [R(z)]_{0,3}^{3,0}&=\eta e(z),&\qquad [R(z)]_{3,0}^{0,3}&=\eta e(z),\notag\\[2pt]
 [R(z)]_{1,2}^{2,1}&=\eta e(z),&\qquad [R(z)]_{2,1}^{1,2}&=\eta e(z).\label{eq:exchangeentries}\\[8pt]
 [R(z)]_{0,0}^{1,1}&=\eta \ell(z),&\qquad [R(z)]_{1,1}^{0,0}&=\eta \ell(z),\notag\\[2pt]
 [R(z)]_{2,2}^{3,3}&=-\eta \ell(z),&\qquad [R(z)]_{3,3}^{2,2}&=-\eta \ell(z),\notag\\[2pt]
 [R(z)]_{0,0}^{2,2}&=-\eta m(z),&\qquad [R(z)]_{2,2}^{0,0}&=\eta m(z),\notag\\[2pt]
 [R(z)]_{1,1}^{3,3}&=-\eta m(z),&\qquad [R(z)]_{3,3}^{1,1}&=\eta m(z),\notag\\[2pt]
 [R(z)]_{0,0}^{3,3}&=-\eta n(z),&\qquad [R(z)]_{3,3}^{0,0}&=\eta n(z),\notag\\[2pt]
 [R(z)]_{1,1}^{2,2}&=-\eta n(z),&\qquad [R(z)]_{2,2}^{1,1}&=\eta n(z).\label{eq:conversionentries}
\end{align}

All other matrix elements vanish.

By \eqref{eq:jacobiweights} and
\eqref{eq:diagonalentries}--\eqref{eq:conversionentries}, we have
\[
 R(z;\eta,t)=\frac{\eta}{z}\mathsf P_g+O(1)
\]
as $z\to0$. For $\eta\ne0$, the normalized $R$-matrix
\[
 \widehat R(z)=\frac{\operatorname{sn}(2z)}{2\eta}R(z)
\]
is holomorphic at $z=0$ and satisfies the regularity condition
$\widehat R(0)=\mathsf P_g$.
\begin{theorem}\label{th:main}
The $R$-matrix defined by \eqref{eq:diagonalentries}--\eqref{eq:conversionentries}
satisfies the graded quantum Yang--Baxter equation \eqref{eq:YBE-additive}.
\end{theorem}
In Section~\ref{sec:classical}, we construct an elliptic classical $r$-matrix for $\mathfrak{gl}(2|2)$ using commuting automorphisms and elliptic functions associated with characters of a finite abelian group, and show that it satisfies the classical Yang--Baxter equation. In Section~\ref{sec:proof}, we relate the classical $r$-matrix to the quantum $R$-matrix defined above and prove Theorem~\ref{th:main} by analyzing the poles of the difference of the two sides of the quantum Yang--Baxter equation.

\section{Construction of the elliptic classical $r$-matrix}\label{sec:classical}
Let $\mathfrak g=\mathfrak{gl}(2|2)=\End(V)$ as a vector space, with the Lie superbracket
$[X,Y]=XY-(-1)^{p(X)p(Y)}YX$ for homogeneous $X,Y$.
A meromorphic function $r(z)$ with values in the even part of
$\mathfrak g\otimes\mathfrak g$
is a solution of the graded classical Yang--Baxter equation if
\begin{equation}\label{eq:CYBE}
 [r_{12}(z),r_{13}(z+w)]+[r_{12}(z),r_{23}(w)]
 +[r_{13}(z+w),r_{23}(w)]=0.
\end{equation}
Equation \eqref{eq:CYBE} is obtained from the coefficient
of $\eta^2$ in \eqref{eq:YBE-additive} under the expansion
\begin{equation}\label{eq:quantization-normalization}
 R(z;\eta,t)=I+\eta r(z)+O(\eta^2),
\end{equation}
where $d_j(0,t)=1$ for $j=0,1,2$.

\subsection{The elliptic curve and the poles of the elliptic functions}\label{subsec:ellipticcurve}
We first determine the poles of the functions in \eqref{eq:jacobiweights}
using an algebraic model of their period torus.
We define
\begin{equation}\label{eq:W}
 W(x)=x(x+1)(x+t^2).
\end{equation}
We consider the elliptic curve
\begin{equation}\label{eq:curve}
 E_t:\quad y^2=W(x),\qquad t\notin\{0,1,-1\}.
\end{equation}
Let $O$ be the point at infinity of $E_t$, which
is the identity element of the group law.
Changing variables from $x$ to $X=x+(1+t^2)/3$,
\eqref{eq:curve} is turned  into the standard Weierstrass form
\[
 4y^2=4X^3-g_2X-g_3,
\]
where
\begin{equation*}
\begin{aligned}
 g_2&=\frac{4}{3}(1-t^2+t^4),\ \ \
 g_3=\frac{4}{27}(1+t^2)(-2+5t^2-2t^4).
\end{aligned}
\end{equation*}
Let $\wp(z)$ be the Weierstrass elliptic function with invariants $g_2$ and $g_3$, satisfying
\[
 \wp'(z)^2=4\wp(z)^3-g_2\wp(z)-g_3,
 \qquad \wp(z)=\frac{1}{z^2}+O(z^2).
\]
Let $\Lambda_t$ denote the period lattice of $\wp(z)$.
To give the generators of $\Lambda_t$ explicitly, we use
the relation
\begin{equation}\label{eq:wp-sn}
 \wp(z)=\frac{1}{\operatorname{sn}^2(z)}+\frac{t^2-2}{3}
\end{equation}
between the Weierstrass elliptic function and the Jacobi
elliptic function introduced in Section~\ref{sec:main}.

For $0<t<1$, let
\[
 K_1=\int_0^1\frac{du}{\sqrt{(1-u^2)(1-(1-t^2)u^2)}},
 \qquad
 K_2=\int_0^1\frac{du}{\sqrt{(1-u^2)(1-t^2u^2)}}
\]
be the complete elliptic integrals of the first kind
with complementary moduli $\sqrt{1-t^2}$ and $t$, respectively.
The real and purely imaginary primitive periods of $\wp(z)$
are $2K_1$ and $2\sqrt{-1}K_2$, respectively. Thus
\begin{equation}\label{eq:period-lattice}
 \Lambda_t=2K_1\mathbb Z+2\sqrt{-1}K_2\mathbb Z.
\end{equation}

For general $t\in\C\setminus\{0,1,-1\}$, the periods in
\eqref{eq:period-lattice} are continued analytically; the lattice they generate
is independent of the continuation path \cite{DLMFJacobi,DLMF}.

The uniformization of $E_t$ is given by
\begin{equation}\label{eq:spectral-uniformization}
 x(z)=\wp(z)-\frac{1+t^2}{3},\qquad y(z)=\frac12\wp'(z).
\end{equation}
The map $P:\C/\Lambda_t\to E_t$ defined by
\[
 P(z)=(x(z),y(z))\quad (z\notin\Lambda_t),\qquad P(0)=O,
\]
is a group isomorphism. We denote the coordinates of a point
$P\in E_t\setminus\{O\}$ by $x(P)$ and $y(P)$, so that
$x(P(z))=x(z)$ and $y(P(z))=y(z)$. In particular,
\begin{equation}\label{eq:uniformization-addition}
 P(z+w)=P(z)+P(w).
\end{equation}
It follows from \eqref{eq:spectral-uniformization} that
\begin{equation}\label{eq:invariant-differential}
 P^*\left(\frac{dx}{2y}\right)=dz.
\end{equation}
For a meromorphic function $f$ on $E_t$, we use the residue convention
\begin{equation}\label{eq:residue-convention}
 \Res_{P=P(z_0)} f(P)
 :=\Res_{P=P(z_0)}\left(f(P)\frac{dx}{2y}\right)
 =\Res_{z=z_0}\bigl(f(P(z))\,dz\bigr).
\end{equation}
The last equality follows from \eqref{eq:invariant-differential}.
For $L_0,H_0\in E_t$, take $z_0,z_1$ such that $P(z_0)=L_0$ and
$P(z_1)=H_0$. By
\eqref{eq:uniformization-addition} and \eqref{eq:residue-convention},
we have
\begin{equation}\label{eq:residue-translation}
\begin{aligned}
 \Res_{P=L_0}f(P+H_0)
 &=\Res_{z=z_0}\bigl(f(P(z+z_1))\,dz\bigr)\\
 &=\Res_{z=z_0+z_1}\bigl(f(P(z))\,dz\bigr)
 =\Res_{P=L_0+H_0}f(P).
\end{aligned}
\end{equation}

Using the parametrization \eqref{eq:spectral-uniformization}, the seven
functions in \eqref{eq:jacobiweights} can be expressed as rational functions
of $x(z)$ and $y(z)$:
{\small
\begin{equation}\label{eq:weights}
\begin{gathered}
 a(z)=-\frac{y(z)(x(z)^2+2t^2x(z)+t^2)(x(z)^2+2x(z)+t^2)}
                  {(x(z)^2-t^2)W(x(z))},\\
 b(z)=-\frac{y(z)(x(z)^2-t^2)}{W(x(z))},\;
 c(z)=-\frac{y(z)(x(z)^2+2x(z)+t^2)}{W(x(z))},\;
 e(z)=-\frac{y(z)(x(z)^2+2t^2x(z)+t^2)}{W(x(z))},\\
 \ell(z)=-\frac{4ty(z)}{x(z)^2-t^2},\;
 m(z)=-\frac{2(x(z)^2+2t^2x(z)+t^2)}{x(z)^2-t^2},\;
 n(z)=-\frac{2t(x(z)^2+2x(z)+t^2)}{x(z)^2-t^2}.
\end{gathered}
\end{equation}
}
These formulas are derived in Appendix~\ref{app:jacobi}
using the duplication formulas \eqref{eq:jac-dup}. In particular, all seven functions
are $\Lambda_t$-periodic. We also use the notation $b(P(z))=b(z)$,
and similarly for the other six functions.

The proof of the classical Yang--Baxter equation,
which will be given in the subsequent subsections,
is based on the fact that a holomorphic function
on an elliptic curve is constant.
We therefore first determine the poles of the
elliptic functions in \eqref{eq:jacobiweights}.
The denominators in \eqref{eq:weights} show that the poles of the seven
functions are contained in the set consisting of $O$ and the seven points
\begin{equation}\label{eq:weight-poles}
 (0,0),\quad (-1,0),\quad (-t^2,0),\quad
 (t,\pm t(t+1)),\quad (-t,\pm t(t-1)).
\end{equation}
To determine the orders of the poles, we use
\begin{equation}\label{eq:coordinate-derivatives}
 x'(z)=2y(z),\qquad y'(z)=W'(x(z)),
\end{equation}
which follow from \eqref{eq:spectral-uniformization}
and $y(z)^2=W(x(z))$.

Let us first examine $a(z)$.
Using \eqref{eq:curve} and \eqref{eq:weights}, we write
\[
 a(z)=-\frac{(x^2+2t^2x+t^2)(x^2+2x+t^2)}
 {(x^2-t^2)y},
 \qquad x=x(z),\quad y=y(z).
\]
At each of the seven points in \eqref{eq:weight-poles},
the numerator is nonzero and exactly one of the factors
$y$ and $x^2-t^2$ vanishes.
By \eqref{eq:coordinate-derivatives}, we have
$y'(z)=W'(x(z))\ne0$ at the three points with $y=0$,
and $(x(z)^2-t^2)'=4x(z)y(z)\ne0$ at the four points
with $x=\pm t$.
At $O$, we have $a(z)=z^{-1}+O(z)$ by \eqref{eq:jacobiweights}.
Thus $a(z)$ has a simple pole at each of the eight points.
In a similar way, we can also show that the other six functions
have at most simple poles, all contained in this set.

We now show that these eight points form a subgroup of $E_t$.

Let $P=(x_1,y_1)$ and $P'=(x_2,y_2)$ be points on $E_t$ with $x_1\ne x_2$.
The addition formulas for $P+P'=(x_3,y_3)$ are
\begin{equation}\label{eq:curve-addition}
\begin{aligned}
 x_3&=\left(\frac{y_2-y_1}{x_2-x_1}\right)^2-(1+t^2)-x_1-x_2,\ \ \
 y_3=-y_1+\frac{y_2-y_1}{x_2-x_1}(x_1-x_3).
\end{aligned}
\end{equation}
These formulas follow by substituting the equation of the line
through $P$ and $P'$ into $y^2=W(x)$ and comparing the
coefficients of the resulting cubic polynomial.
For $P=P'$ with $y_1\ne 0$, the slope
$(y_2-y_1)/(x_2-x_1)$ is replaced by the slope
$W'(x_1)/(2y_1)$ of the tangent line to $E_t$ at $P$,
obtained by differentiating $y^2=W(x)$. Thus the formulas for
$2P=(x_3,y_3)$ are
\begin{equation}\label{eq:curve-doubling}
\begin{aligned}
 x_3&=\left(\frac{W'(x_1)}{2y_1}\right)^2-(1+t^2)-2x_1,\ \ \
 y_3=-y_1+\frac{W'(x_1)}{2y_1}(x_1-x_3).
\end{aligned}
\end{equation}
Since $-P=(x_1,-y_1)$, the three points
$
 (0,0),\ (-1,0),\ (-t^2,0)
$
have order two.

Let $T=(t,t(t+1))$ and $S=(-1,0)$.
To compute $2T$, we use \eqref{eq:curve-doubling}.
By \eqref{eq:W}, we have $W'(t)=2t(t+1)^2$.
The slope of the tangent line to $E_t$ at $T$ is therefore
\[
 \frac{W'(t)}{2t(t+1)}=t+1.
\]
Substituting this into \eqref{eq:curve-doubling} with
$x_1=t$ and $y_1=t(t+1)$ gives $2T=(0,0)$.
Next, setting $P=T$ and $P'=S$ in \eqref{eq:curve-addition}, we find that
the slope of the line through $T$ and $S$ is
\[
 \frac{0-t(t+1)}{-1-t}=t,
\]
which gives $T+S=(-t,t(t-1))$.
Finally, setting $P=2T$ and $P'=S$ in \eqref{eq:curve-addition},
we obtain $2T+S=(-t^2,0)$.
Since $T$ has order four, $S$ has order two, and $S\ne 2T$,
we obtain the subgroup
\begin{equation}\label{eq:torsion-subgroup}
 H=\langle T,S\rangle=\{jT+kS\mid j=0,1,2,3,\ k=0,1\}
 \simeq\mathbb Z_4\times\mathbb Z_2.
\end{equation}
Using also $3T=-T$ and $3T+S=-(T+S)$,
we obtain the coordinates of all eight points of $H$,
as listed in Table~\ref{tab:torsion}.
Thus $H$ is precisely the pole set of $a(z)$,
and the poles of the other six functions are contained in $H$.

For later use, we also introduce the subgroup
\begin{equation}\label{eq:two-torsion}
 K=\langle2T,S\rangle=\{O,(0,0),(-1,0),(-t^2,0)\}
 =E_t[2],
\end{equation}
where $E_t[2]=\{P\in E_t\mid 2P=O\}$ is the two-torsion subgroup of $E_t$.

\begin{table}[htbp]
\centering
\caption{The points $jT+kS$ of $H$ and their coordinates.}
\label{tab:torsion}
\begin{tabular}{cccc}
\toprule
$(j,k)$ & $jT+kS$ & $x$ & $y$\\
\midrule
$(0,0)$ & $O$     & \multicolumn{2}{c}{--}\\
$(0,1)$ & $S$     & $-1$   & $0$\\
$(1,0)$ & $T$     & $t$    & $t(t+1)$\\
$(1,1)$ & $T+S$   & $-t$   & $t(t-1)$\\
$(2,0)$ & $2T$    & $0$    & $0$\\
$(2,1)$ & $2T+S$  & $-t^2$ & $0$\\
$(3,0)$ & $3T$    & $t$    & $-t(t+1)$\\
$(3,1)$ & $3T+S$  & $-t$   & $-t(t-1)$\\
\bottomrule
\end{tabular}
\end{table}

\subsection{The Belavin--Drinfeld method}
Our construction follows the method of Belavin and Drinfeld \cite{BD}
and its extension to Lie superalgebras by Leites and Serganova \cite{LS}.

Let $E_{ij}$ be the matrix units defined by $E_{ij}|k\rangle=\delta_{jk}|i\rangle$.
The parity of $E_{ij}$ is $p_i+p_j$ modulo $2$.
By the graded tensor product convention,
\[
(E_{ki}\otimes E_{lj})|a,b\rangle
=(-1)^{p_a(p_l+p_j)}\delta_{ia}\delta_{jb}|k,l\rangle.
\]

We use the supertrace $\str(X)=\sum_{i=0}^3(-1)^{p_i}\langle i|X|i\rangle$.
The Casimir tensor associated with the supertrace
form $(X,Y)=\str(XY)$ is given by
\begin{equation}\label{eq:casimir}
 \Omega=\sum_{i,j=0}^3(-1)^{p_j}E_{ij}\otimes E_{ji}.
\end{equation}

Note that $\Omega=\mathsf P_g$ when acting on
$V\otimes V$, since
\begin{align*}
 \Omega|a,b\rangle
 &=\sum_{i,j=0}^3(-1)^{p_j}
 (E_{ij}\otimes E_{ji})|a,b\rangle
 =(-1)^{p_a+(p_a+p_b)p_a}|b,a\rangle
 =(-1)^{p_ap_b}|b,a\rangle.
\end{align*}

The rational function $r(z)=\Omega/z$ is a solution of \eqref{eq:CYBE}.
This follows from the invariance of the Casimir tensor,
\begin{equation}\label{eq:casimir-invariance}
 [\Omega,X\otimes1+1\otimes X]=0,
 \qquad X\in\mathfrak g,
\end{equation}
which implies
\begin{align*}
 [\Omega_{12},\Omega_{13}+\Omega_{23}]=
 [\Omega_{12}+\Omega_{13},\Omega_{23}]=0.
\end{align*}
Hence
\[
 [\Omega_{12},\Omega_{13}]
 =-[\Omega_{12},\Omega_{23}]
 =[\Omega_{13},\Omega_{23}].
\]
Substituting $r(z)=\Omega/z$ into the left-hand side of
\eqref{eq:CYBE} and using these relations, we obtain
\begin{align*}
 &\frac{[\Omega_{12},\Omega_{13}]}{z(z+w)}
 +\frac{[\Omega_{12},\Omega_{23}]}{zw}
 +\frac{[\Omega_{13},\Omega_{23}]}{(z+w)w}
 =\left(\frac{1}{z(z+w)}-\frac{1}{zw}
 +\frac{1}{(z+w)w}\right)[\Omega_{12},\Omega_{13}]=0.
\end{align*}
We now seek an elliptic solution of \eqref{eq:CYBE} with the same
principal part at $z=0$,
\begin{equation*}
 r(z)=\frac{\Omega}{z}+O(1).
\end{equation*}
Since the sum of the residues of an elliptic function in a fundamental
period parallelogram is zero, an elliptic $r$-matrix with residue
$\Omega$ at $z=0$ must have other poles.
Motivated by the poles of the elliptic functions in
\eqref{eq:jacobiweights} determined in the previous subsection,
we seek an elliptic $r$-matrix with simple poles at the points of the
subgroup $H$ in \eqref{eq:torsion-subgroup}.

Following Belavin and Drinfeld \cite[Sec.~5]{BD},
we use the transformation properties of $r(P)$ under translations
by elements of $H$ to prove that the left-hand side of
\eqref{eq:CYBE} is holomorphic and vanishes.
We formulate this method as the following proposition
(see also \cite[Sec.~5]{Nazarov}), where
$\operatorname{Aut}(\mathfrak g)$ denotes the group of even Lie
superalgebra automorphisms.

\begin{prop}\label{prop:cybecriterion}
Let $\sigma:H\to\operatorname{Aut}(\mathfrak g)$ be a group homomorphism
such that $\sigma_{L_0}=\sigma(L_0)$ preserves the supertrace form for
all $L_0\in H$. Suppose that a meromorphic function $r(P)$ with values in
the even part of $\mathfrak g\otimes\mathfrak g$ has the following properties:
\begin{enumerate}
 \item Its poles are contained in $H$ and are at most simple, and
 $\Res_{P=O}r(P)=\Omega$.
 \item The graded skew symmetry
 \begin{equation}\label{eq:criterion-skew}
 r_{21}(-P)=-r_{12}(P)
 \end{equation}
 holds, where $r_{21}(P)=\tau_g(r(P))$ and
 $\tau_g$ denotes the graded interchange of the two tensor factors:
 \begin{equation}\label{eq:graded-interchange}
  \tau_g(X\otimes Y)=(-1)^{p(X)p(Y)}Y\otimes X
 \end{equation}
 for homogeneous $X,Y\in\mathfrak g$.
 \item For every $L_0\in H$,
 \begin{equation}\label{eq:rcovariance}
 r(P+L_0)=(\sigma_{L_0}\otimes1)r(P).
 \end{equation}
\end{enumerate}
If the common fixed subspace
\[
 \mathfrak g^H=\{X\in\mathfrak g:\sigma_{L_0}X=X\text{ for all }L_0\in H\}
\]
is zero, then $r(z)=r(P(z))$ satisfies the classical Yang--Baxter equation \eqref{eq:CYBE}.
\end{prop}
\begin{proof}
Let $P_1=P(z)$ and $P_2=P(w)$. We write the left-hand side of
\eqref{eq:CYBE} as
\begin{equation}\label{eq:classical-residual}
 \mathcal F(P_1,P_2)=[r_{12}(P_1),r_{13}(P_1+P_2)]
 +[r_{12}(P_1),r_{23}(P_2)]
 +[r_{13}(P_1+P_2),r_{23}(P_2)],
\end{equation}
which takes values in $\mathfrak g^{\otimes3}$.

Fix $w$ such that $P(w)\notin H$ and regard
$\mathcal F(P(z),P(w))$ as an elliptic function of $z$.
The possible poles of $\mathcal F(P(z),P(w))$ are at
\[
 P(z)=L_0\quad\text{or}\quad P(z+w)=L_0,
 \qquad L_0\in H.
\]
By \eqref{eq:uniformization-addition}, the latter condition
is equivalent to $P(z)\in H-P(w):=\{L_0-P(w)\mid L_0\in H\}.$
Since $H$ is a subgroup and $P(w)\notin H$, the two sets
$H$ and $H-P(w)$ are disjoint. Hence all the poles are at most simple.
We first show that the residues of $\mathcal F(P(z),P(w))$
at $z=0$ and $z=-w$ vanish, and then use \eqref{eq:rcovariance}
to show that the residues at the remaining possible poles vanish as well.

By the first condition of Proposition~\ref{prop:cybecriterion}
and \eqref{eq:residue-convention}, we have
\begin{equation}\label{eq:classical-laurent-zero}
 r(P(z))=\frac{\Omega}{z}+O(1),\qquad
 r(P(z+w))=r(P(w))+O(z).
\end{equation}
Using \eqref{eq:classical-laurent-zero} in \eqref{eq:classical-residual},
we obtain
\begin{align*}
 \Res_{z=0}\bigl(\mathcal F(P(z),P(w))\,dz\bigr)
 &=[\Omega_{12},r_{13}(P(w))]+[\Omega_{12},r_{23}(P(w))]\\
 &=[\Omega_{12},r_{13}(P(w))+r_{23}(P(w))].
\end{align*}
Let
\[
 r(P(w))=\sum_a X_a(w)\otimes Y_a(w),
\]
where $X_a(w)$ and $Y_a(w)$ are homogeneous elements of $\mathfrak g$.
Then
\[
 r_{13}(P(w))+r_{23}(P(w))
 =\sum_a(X_a(w)\otimes1+1\otimes X_a(w))\otimes Y_a(w),
\]
and hence
\begin{align*}
 [\Omega_{12},r_{13}(P(w))+r_{23}(P(w))]
 =\sum_a[\Omega,X_a(w)\otimes1+1\otimes X_a(w)]\otimes Y_a(w)=0
\end{align*}
by \eqref{eq:casimir-invariance}.

Since $P(-w)=-P(w)\notin H$, we use \eqref{eq:classical-laurent-zero}
with $z=\epsilon$ and $w$ replaced by $-w$. Setting $z=-w+\epsilon$
in $\mathcal F(P(z),P(w))$, we have
\begin{equation}\label{eq:classical-laurent-minus-w}
 r(P(-w+\epsilon))=r(P(-w))+O(\epsilon),\qquad
 r(P(\epsilon))=\frac{\Omega}{\epsilon}+O(1)
\end{equation}
as $\epsilon\to0$. Using \eqref{eq:classical-residual} and
\eqref{eq:classical-laurent-minus-w}, we obtain
\begin{align*}
 \Res_{z=-w}\bigl(\mathcal F(P(z),P(w))\,dz\bigr)
 &=[r_{12}(P(-w)),\Omega_{13}]+[\Omega_{13},r_{23}(P(w))]\\
 &=[r_{12}(P(-w))+r_{32}(P(-w)),\Omega_{13}]
 =0.
\end{align*}
The second equality follows from \eqref{eq:criterion-skew}, which gives
$r_{23}(P(w))=-r_{32}(P(-w))$, and the last equality follows from
\eqref{eq:casimir-invariance} on the first and third tensor factors.

We now show that the residues at the other possible poles also vanish.
Let $L_0$ be an arbitrary element of $H$, and let $(\sigma_{L_0})_1$
denote the action of $\sigma_{L_0}$ on the first tensor factor. Using
\eqref{eq:rcovariance} in \eqref{eq:classical-residual}, we have
\begin{align*}
 \mathcal F(P_1+L_0,P_2)
 ={}&[(\sigma_{L_0})_1r_{12}(P_1),
      (\sigma_{L_0})_1r_{13}(P_1+P_2)]
 +[(\sigma_{L_0})_1r_{12}(P_1),r_{23}(P_2)]\\
 &+[(\sigma_{L_0})_1r_{13}(P_1+P_2),r_{23}(P_2)]\\
 ={}&(\sigma_{L_0})_1\mathcal F(P_1,P_2).
\end{align*}
The last equality follows from the fact that $\sigma_{L_0}$ is an even
Lie superalgebra automorphism. In the first commutator, the Lie bracket
is taken in the first tensor factor, and we use
\[
 [\sigma_{L_0}(X),\sigma_{L_0}(Y)]=\sigma_{L_0}([X,Y]),
 \qquad X,Y\in\mathfrak g.
\]

Let $z_0$ be such that $P(z_0)=L_0$. By
\eqref{eq:uniformization-addition}, $P(z+z_0)=P(z)+L_0$, so the above
identity gives
\begin{equation}\label{eq:F-translation}
 \mathcal F(P(z+z_0),P(w))
 =(\sigma_{L_0})_1\mathcal F(P(z),P(w)).
\end{equation}
Using \eqref{eq:F-translation} and changing the residue variable, we obtain
\begin{align*}
 \Res_{z=z_0}\bigl(\mathcal F(P(z),P(w))\,dz\bigr)
 &=(\sigma_{L_0})_1\Res_{z=0}\bigl(\mathcal F(P(z),P(w))\,dz\bigr)=0,\\
 \Res_{z=z_0-w}\bigl(\mathcal F(P(z),P(w))\,dz\bigr)
 &=(\sigma_{L_0})_1\Res_{z=-w}\bigl(\mathcal F(P(z),P(w))\,dz\bigr)=0.
\end{align*}
Thus $\mathcal F(P(z),P(w))$ is holomorphic as an elliptic function of
$z$ and hence independent of $z$. We write
\begin{equation*}
 \mathcal F(P(z),P(w))=C(w).
\end{equation*}
From \eqref{eq:F-translation} we have
\[
 (\sigma_{L_0})_1 C(w)=C(w)\qquad(L_0\in H),
\]
and hence
\begin{equation*}
 C(w)\in\mathfrak g^H\otimes\mathfrak g\otimes\mathfrak g.
\end{equation*}
By assumption, $\mathfrak g^H=0$ and therefore $C(w)=0$.
Since $w$ was chosen arbitrarily with $P(w)\notin H$,
we conclude that $\mathcal F(P(z),P(w))$ vanishes identically
as a meromorphic function of $z$ and $w$.
This proves \eqref{eq:CYBE}.
\end{proof}

\subsection{Automorphisms of $\mathfrak{gl}(2|2)$ and decomposition of the Casimir tensor}
\label{subsec:fourierprelim}
To apply Proposition~\ref{prop:cybecriterion}, we seek a group
homomorphism $\sigma:H\to\operatorname{Aut}(\mathfrak g)$
such that $\sigma_{L_0}$ preserves the supertrace form for all
$L_0\in H$ and $\mathfrak g^H=0$.
Since $H=\langle T,S\rangle\simeq\mathbb Z_4\times\mathbb Z_2$,
we seek two commuting automorphisms $\alpha$ and $\beta$
of $\mathfrak g$ corresponding to $T$ and $S$, respectively.

Let the supertranspose be defined by
\[
 (E_{ij})^{\rm st}=(-1)^{p_i(p_i+p_j)}E_{ji}.
\]
Set $s_0=s_2=1$ and $s_1=s_3=-1$.
We introduce two automorphisms of $\mathfrak g$ by
\begin{equation}\label{eq:aut}
 \alpha(X)=-X^{\rm st},\qquad
 \beta(X)=\operatorname{diag}(s_0,s_1,s_2,s_3)
 X\operatorname{diag}(s_0,s_1,s_2,s_3).
\end{equation}
They satisfy
\begin{equation}\label{eq:aut-relations}
 \alpha^4=\beta^2=\id,\qquad \alpha\beta=\beta\alpha.
\end{equation}
For homogeneous elements $X,Y\in\mathfrak g$, we have
\[
 (XY)^{\rm st}=(-1)^{p(X)p(Y)}Y^{\rm st}X^{\rm st},
\]
from which we obtain
\[
 \alpha([X,Y])=[\alpha(X),\alpha(Y)].
\]
Thus $\alpha$ is a Lie superalgebra automorphism.
By its definition, $\beta$ is also a Lie superalgebra automorphism.
The relations \eqref{eq:aut-relations} can be checked from their actions
on the matrix units:
\begin{equation}\label{eq:aut-matrix-units}
\begin{aligned}
 \alpha(E_{ij})&=-(-1)^{p_i(p_i+p_j)}E_{ji},
 &\qquad \beta(E_{ij})&=s_is_jE_{ij},\\
 \alpha^2(E_{ij})&=(-1)^{p_i+p_j}E_{ij},
 &\qquad \alpha\beta(E_{ij})&=\beta\alpha(E_{ij})
 =-s_is_j(-1)^{p_i(p_i+p_j)}E_{ji}.
\end{aligned}
\end{equation}
The automorphisms $\alpha$ and $\beta$ also preserve the supertrace form.
Indeed, for homogeneous $X,Y$, we have
\begin{align*}
 \str(\alpha(X)\alpha(Y))
 &=\str(X^{\rm st}Y^{\rm st})
 =(-1)^{p(X)p(Y)}\str((YX)^{\rm st})
 =(-1)^{p(X)p(Y)}\str(YX)=\str(XY).
\end{align*}
The corresponding identity for $\beta$ follows from its definition.

By \eqref{eq:aut-relations}, we can define a group homomorphism
\begin{equation}\label{eq:sigma}
 \sigma:H\longrightarrow\operatorname{Aut}(\mathfrak g),\qquad
 \sigma_{jT+kS}=\alpha^j\beta^k.
\end{equation}
Each $\sigma_{L_0}$ preserves the supertrace form.

To satisfy the residue condition and the transformation law
\eqref{eq:rcovariance} in Proposition~\ref{prop:cybecriterion},
we decompose the Casimir tensor $\Omega$
into components on which each $\sigma_{L_0}\otimes1$ acts by scalar
multiplication, so that the components do not mix under the action
of $H$ on the first tensor factor.
More precisely, we decompose $\Omega$ according to the simultaneous
eigenspaces of $\alpha\otimes1$ and $\beta\otimes1$ as
\[
 \Omega=\sum_{g=0}^3\sum_{h=0}^1\Omega_{gh}.
\]
We then seek an $r$-matrix of the form
\begin{equation}\label{eq:initial-classical-ansatz}
 r(P)=\sum_{g=0}^3\sum_{h=0}^1 f_{gh}(P)\Omega_{gh},
\end{equation}
where the $f_{gh}(P)$ are scalar meromorphic functions on $E_t$ to be
determined. Thus \eqref{eq:rcovariance} reduces to a transformation
law for each $f_{gh}(P)$ corresponding to a nonzero component
$\Omega_{gh}$.
We will construct these functions explicitly in
Subsection~\ref{subsec:charconstruction} and show in
Subsection~\ref{subsec:charweights} that they are linear combinations
of the Jacobi elliptic functions in \eqref{eq:jacobiweights}.

Since $\alpha$ and $\beta$ commute and have finite order,
they are simultaneously diagonalizable. Thus we have the decomposition
\[
 \mathfrak g=\bigoplus_{g=0}^3\bigoplus_{h=0}^1\mathfrak g_{gh},
\]
where
\[
 \mathfrak g_{gh}=\{X\in\mathfrak g:\alpha X=(\sqrt{-1})^gX,
 \beta X=(-1)^hX\},\qquad 0\le g\le3,\quad 0\le h\le1.
\]
By \eqref{eq:sigma}, for $X\in\mathfrak g_{gh}$ we have
\begin{equation}\label{eq:sigma-eigenvalue}
 \sigma_{jT+kS}(X)=\alpha^j\beta^k(X)
 =(\sqrt{-1})^{gj}(-1)^{hk}X.
\end{equation}
The scalar factor in \eqref{eq:sigma-eigenvalue} defines a character
$\chi_{gh}:H\to\C^\times$ (a group homomorphism) given by
\begin{equation}\label{eq:character-definition}
 \chi_{gh}(jT+kS)=(\sqrt{-1})^{gj}(-1)^{hk},\qquad
 g\in\mathbb Z/4,\ h\in\mathbb Z/2.
\end{equation}
Thus the action of $H$ on each simultaneous eigenspace
$\mathfrak g_{gh}$ is described by the character $\chi_{gh}$.
We have
\begin{equation}\label{eq:inverse-character}
 \chi_{gh}(-L_0)=\chi_{-g,-h}(L_0)
 =\chi_{gh}(L_0)^{-1},\qquad L_0\in H,
\end{equation}
where the first and second indices are taken modulo $4$ and $2$,
respectively. The values of the characters are given in
Table~\ref{tab:characters}.
\begin{table}[htbp]\centering\small
\caption{The values of the characters of $H$.}\label{tab:characters}
\begin{tabular}{c|rrrr|rrrr}\toprule
 $\chi_{gh}$ & $O$&$T$&$2T$&$3T$&$S$&$T+S$&$2T+S$&$3T+S$\\\midrule
$\chi_{00}$&$1$&$1$&$1$&$1$&$1$&$1$&$1$&$1$\\
$\chi_{01}$&$1$&$1$&$1$&$1$&$-1$&$-1$&$-1$&$-1$\\
$\chi_{10}$&$1$&$\sqrt{-1}$&$-1$&$-\sqrt{-1}$&$1$&$\sqrt{-1}$&$-1$&$-\sqrt{-1}$\\
$\chi_{11}$&$1$&$\sqrt{-1}$&$-1$&$-\sqrt{-1}$&$-1$&$-\sqrt{-1}$&$1$&$\sqrt{-1}$\\
$\chi_{20}$&$1$&$-1$&$1$&$-1$&$1$&$-1$&$1$&$-1$\\
$\chi_{21}$&$1$&$-1$&$1$&$-1$&$-1$&$1$&$-1$&$1$\\
$\chi_{30}$&$1$&$-\sqrt{-1}$&$-1$&$\sqrt{-1}$&$1$&$-\sqrt{-1}$&$-1$&$\sqrt{-1}$\\
$\chi_{31}$&$1$&$-\sqrt{-1}$&$-1$&$\sqrt{-1}$&$-1$&$\sqrt{-1}$&$1$&$-\sqrt{-1}$\\\bottomrule
\end{tabular}
\end{table}

To decompose the Casimir tensor explicitly, we first construct the
projection operators onto the simultaneous eigenspaces $\mathfrak g_{gh}$.
For this purpose, we use the orthogonality relation of the characters of $H$:
\begin{equation}\label{eq:character-orthogonality}
 \frac18\sum_{L_0\in H}\chi_{gh}(L_0)^{-1}\chi_{g'h'}(L_0)
 =\delta_{g,g'}\delta_{h,h'}.
\end{equation}
Indeed,
\begin{align*}
 \frac18\sum_{L_0\in H}\chi_{gh}(L_0)^{-1}\chi_{g'h'}(L_0)
 &=\left(\frac14\sum_{j=0}^3(\sqrt{-1})^{(g'-g)j}\right)
 \left(\frac12\sum_{k=0}^1(-1)^{(h'-h)k}\right)
 =\delta_{g,g'}\delta_{h,h'}.
\end{align*}
In particular, taking $(g,h)=(0,0)$ in
\eqref{eq:character-orthogonality}, we have
\[
 \sum_{L_0\in H}\chi_{g'h'}(L_0)=0,
 \qquad (g',h')\ne(0,0).
\]
Using this orthogonality relation, we define
\begin{equation}\label{eq:eigenspace-projection}
 \mathcal P_{gh}=\frac18\sum_{j=0}^3\sum_{k=0}^1
 (\sqrt{-1})^{-gj}(-1)^{-hk}\alpha^j\beta^k.
\end{equation}
For $X\in\mathfrak g_{g'h'}$, it follows from
\eqref{eq:character-orthogonality} and
$\alpha^j\beta^k(X)=(\sqrt{-1})^{g'j}(-1)^{h'k}X$ that
\begin{align*}
 \mathcal P_{gh}(X)
 &=\frac18\sum_{j=0}^3\sum_{k=0}^1
 (\sqrt{-1})^{(g'-g)j}(-1)^{(h'-h)k}X
 =\delta_{g,g'}\delta_{h,h'}X.
\end{align*}
Hence $\mathcal P_{gh}$ is the projection onto $\mathfrak g_{gh}$, and
\[
 \mathcal P_{gh}\mathcal P_{g'h'}
 =\delta_{g,g'}\delta_{h,h'}\mathcal P_{gh},\qquad
 \sum_{g=0}^3\sum_{h=0}^1\mathcal P_{gh}=\id.
\]

We now determine the simultaneous eigenspaces explicitly and verify
that $\mathfrak g^H=0$.
Using \eqref{eq:aut-matrix-units}, we find, for example, that
\[
 \alpha(E_{02}+\sqrt{-1}E_{20})
 =\sqrt{-1}(E_{02}+\sqrt{-1}E_{20}),\qquad
 \beta(E_{02}+\sqrt{-1}E_{20})=E_{02}+\sqrt{-1}E_{20}.
\]
Hence $E_{02}+\sqrt{-1}E_{20}\in\mathfrak g_{10}$.
Similarly, we obtain the bases of the simultaneous eigenspaces listed
in Table~\ref{tab:eigenspaces}.
\begin{table}[htbp]\centering\small
\caption{The simultaneous eigenspaces of $\alpha$ and $\beta$.}\label{tab:eigenspaces}
\begin{tabular}{c|l|c}\toprule
$(g,h)$&Basis&Dimension\\\midrule
$(0,0)$&$\varnothing$&0\\
$(2,0)$&$E_{00},E_{11},E_{22},E_{33}$&4\\
$(0,1)$&$E_{01}-E_{10},\ E_{23}-E_{32}$&2\\
$(2,1)$&$E_{01}+E_{10},\ E_{23}+E_{32}$&2\\
$(1,0)$&$E_{02}+\sqrt{-1}E_{20},\ E_{13}+\sqrt{-1}E_{31}$&2\\
$(3,0)$&$E_{02}-\sqrt{-1}E_{20},\ E_{13}-\sqrt{-1}E_{31}$&2\\
$(1,1)$&$E_{03}+\sqrt{-1}E_{30},\ E_{12}+\sqrt{-1}E_{21}$&2\\
$(3,1)$&$E_{03}-\sqrt{-1}E_{30},\ E_{12}-\sqrt{-1}E_{21}$&2\\\bottomrule
\end{tabular}
\end{table}
In particular, $\mathfrak g_{00}=0$ and hence
$
 \mathfrak g^H=\mathfrak g_{00}=0,
$
as required in Proposition~\ref{prop:cybecriterion}.

To determine how the simultaneous eigenspaces in the first and second
tensor factors of the Casimir tensor are related, we examine their pairing
under the supertrace form.
Since $\alpha$ and $\beta$ preserve the supertrace form, for
$X\in\mathfrak g_{gh}$ and $Y\in\mathfrak g_{g'h'}$ we have
\[
 (X,Y)=(\sqrt{-1})^{g+g'}(X,Y),\qquad
 (X,Y)=(-1)^{h+h'}(X,Y).
\]
Thus $(X,Y)=0$ unless $g+g'=0$ modulo $4$ and $h+h'=0$ modulo $2$.
Since the supertrace form is nondegenerate on $\mathfrak g$,
its restriction to $\mathfrak g_{gh}\times\mathfrak g_{-g,-h}$
is a nondegenerate pairing.

We now apply the projections \eqref{eq:eigenspace-projection}
to the first tensor factor of the Casimir tensor $\Omega$
in \eqref{eq:casimir}:
\begin{equation}\label{eq:projection}
\begin{aligned}
 \Omega_{gh}&:=(\mathcal P_{gh}\otimes1)\Omega
 =\frac18\sum_{k=0}^3\sum_{l=0}^1(\sqrt{-1})^{-gk}(-1)^{-hl}
 (\alpha^k\beta^l\otimes1)\Omega,\\
 \Omega&=\sum_{g=0}^3\sum_{h=0}^1\Omega_{gh}.
\end{aligned}
\end{equation}
By the pairing of the simultaneous eigenspaces described above,
the dual basis elements in the second tensor factor lie in the eigenspace
with the inverse character. Hence
\begin{equation}\label{eq:casimir-eigenspace-pairing}
 \Omega_{gh}\in\mathfrak g_{gh}\otimes\mathfrak g_{-g,-h}.
\end{equation}
In particular, $\Omega_{00}=0$ since $\mathfrak g_{00}=0$.
It follows from \eqref{eq:sigma-eigenvalue} and
\eqref{eq:character-definition} that
\begin{equation}\label{eq:casimir-character}
 (\sigma_{L_0}\otimes1)\Omega_{gh}=\chi_{gh}(L_0)\Omega_{gh}.
\end{equation}

Since $\Omega_{00}=0$, the proposed form \eqref{eq:initial-classical-ansatz}
of the elliptic $r$-matrix reduces to
\begin{equation}\label{eq:classical-ansatz}
 r(P)=\sum_{(g,h)\ne(0,0)}f_{gh}(P)\Omega_{gh},
\end{equation}
where $f_{gh}(P)$ are scalar meromorphic functions on $E_t$.
To satisfy the pole condition in Proposition~\ref{prop:cybecriterion},
we require that the poles of each $f_{gh}(P)$ be contained in $H$
and be at most simple.
To satisfy the transformation law \eqref{eq:rcovariance},
we require
\begin{equation}\label{eq:motiv-character}
 f_{gh}(P+L_0)=\chi_{gh}(L_0)f_{gh}(P),\qquad L_0\in H.
\end{equation}
Indeed, by \eqref{eq:casimir-character}, \eqref{eq:classical-ansatz}
and \eqref{eq:motiv-character}, we have
\begin{align*}
 r(P+L_0)
 &=\sum_{(g,h)\ne(0,0)}f_{gh}(P+L_0)\Omega_{gh}
 =\sum_{(g,h)\ne(0,0)}\chi_{gh}(L_0)f_{gh}(P)\Omega_{gh}\\
 &=\sum_{(g,h)\ne(0,0)}f_{gh}(P)(\sigma_{L_0}\otimes1)\Omega_{gh}
 =(\sigma_{L_0}\otimes1)r(P).
\end{align*}
To satisfy the residue condition in Proposition~\ref{prop:cybecriterion},
we require $\Res_O f_{gh}=1$ for $(g,h)\ne(0,0)$.
Then $\Res_O r=\Omega$ by \eqref{eq:projection},
\eqref{eq:classical-ansatz} and $\Omega_{00}=0$.
By \eqref{eq:residue-translation} and \eqref{eq:motiv-character}, we have
\[
 \Res_{P=L_0}f_{gh}(P)
 =\Res_{P=O}f_{gh}(P+L_0)
 =\chi_{gh}(L_0)\Res_{P=O}f_{gh}(P)
 =\chi_{gh}(L_0),\qquad L_0\in H.
\]
For $(g,h)\ne(0,0)$, the sum of these residues is zero by
\eqref{eq:character-orthogonality}. Thus the prescribed residues
are compatible with the residue theorem on $E_t$.
We note that for the trivial character, the sum of the prescribed
residues would be eight, but this character does not occur in
\eqref{eq:classical-ansatz} since $\Omega_{00}=0$.

Thus, to satisfy the pole and residue conditions and the
transformation law \eqref{eq:rcovariance} in
Proposition~\ref{prop:cybecriterion}, it suffices to construct,
for each nontrivial character $\chi_{gh}$, a scalar meromorphic
function $f_{gh}(P)$ with at most simple poles, all contained in $H$,
satisfying \eqref{eq:motiv-character} and $\Res_O f_{gh}=1$.
In the next subsection we construct these functions explicitly and
establish the identity $f_{gh}(-P)=-f_{-g,-h}(P)$,
which will be used to verify the graded skew symmetry required
in the proposition.

\subsection{Construction of elliptic functions associated with characters}\label{subsec:charconstruction}
As shown in the previous subsection, to satisfy the pole and residue
conditions and the transformation law \eqref{eq:rcovariance} for
\eqref{eq:classical-ansatz}, it suffices to construct scalar meromorphic
functions $f_{gh}(P)$ on $E_t$ for $(g,h)\ne(0,0)$ satisfying
\eqref{eq:motiv-character},
with simple poles at the points of $H$, residue $\chi_{gh}(L_0)$ at each
$L_0\in H$, and no other poles. We now construct these functions explicitly.

For this purpose, for each $L_0\in H\setminus\{O\}$,
we first construct a meromorphic function on $E_t$
with a simple pole of residue $1$ at $L_0$,
a simple pole of residue $-1$ at $O$,
and no other poles.
Let $L_0=(a_0,b_0)\in H\setminus\{O\}$
and define
\begin{equation}\label{eq:G-function}
 G_{L_0}(P)=\frac{y(P)+b_0}{x(P)-a_0}.
\end{equation}
Since $x(P)=a_0$ only at $P=L_0$ and $P=-L_0$,
and the coordinate functions $x$ and $y$ have poles only at $O$,
the only possible poles of $G_{L_0}(P)$ are at $L_0$, $-L_0$ and $O$.
We examine the behavior of $G_{L_0}(P)$ at these points
using \eqref{eq:residue-convention}.
Choose $z_0$ such that $P(z_0)=L_0$. If $b_0\ne0$, Taylor expansion
using \eqref{eq:coordinate-derivatives} gives
\begin{align*}
 x(z_0+\epsilon)=a_0+2b_0\epsilon+W'(a_0)\epsilon^2+O(\epsilon^3),\ \ \
 y(z_0+\epsilon)=b_0+W'(a_0)\epsilon+O(\epsilon^2)
\end{align*}
as $\epsilon\to0$. Substituting these expressions into
\eqref{eq:G-function}, we obtain
\[
 G_{L_0}(P(z_0+\epsilon))
 =\frac{2b_0+W'(a_0)\epsilon+O(\epsilon^2)}
 {2b_0\epsilon+W'(a_0)\epsilon^2+O(\epsilon^3)}
 =\frac1\epsilon+O(\epsilon).
\]
At $-L_0=(a_0,-b_0)$ the numerator in \eqref{eq:G-function} also
vanishes. By \eqref{eq:coordinate-derivatives}, $x'(-z_0)=-2b_0\ne0$,
so the singularity is removable. Taking the ratio of the first derivatives
in \eqref{eq:G-function}, we obtain
\begin{equation}\label{eq:G-opposite-point}
 G_{L_0}(-L_0)=-\frac{W'(a_0)}{2b_0}.
\end{equation}

If $b_0=0$, we have $W'(a_0)\ne0$ since $E_t$ is nonsingular. In this case
\eqref{eq:coordinate-derivatives} gives
\begin{align*}
 x(z_0+\epsilon)=a_0+W'(a_0)\epsilon^2+O(\epsilon^4),\ \ \
 y(z_0+\epsilon)=W'(a_0)\epsilon+O(\epsilon^3)
\end{align*}
as $\epsilon\to0$. Hence
\[
 G_{L_0}(P(z_0+\epsilon))
 =\frac{W'(a_0)\epsilon+O(\epsilon^3)}
 {W'(a_0)\epsilon^2+O(\epsilon^4)}
 =\frac1\epsilon+O(\epsilon).
\]
Therefore, we have
\begin{equation}\label{eq:G-local-expansion}
 G_{L_0}(P(z_0+\epsilon))=\frac{1}{\epsilon}+O(\epsilon)
\end{equation}
as $\epsilon\to0$ for arbitrary $b_0$.

Finally, by \eqref{eq:spectral-uniformization}, as $z\to0$ we have
\[
 x(z)=z^{-2}+O(1),\qquad y(z)=-z^{-3}+O(z),
\]
and thus $G_{L_0}(P(z))=-z^{-1}+O(z)$.
We conclude that the only poles of $G_{L_0}(P)$ are
simple poles at $L_0$ and $O$, with
\begin{equation}\label{eq:G-residues}
 \Res_{P=L_0}G_{L_0}(P)=1,\qquad \Res_{P=O}G_{L_0}(P)=-1.
\end{equation}

Let $\chi=\chi_{gh}$ be a nontrivial character of $H$. To obtain a
function with the prescribed residues, we take the linear combination
\begin{equation}\label{eq:F-character}
 F_\chi(P)=\sum_{L_0\in H\setminus\{O\}}\chi(L_0)G_{L_0}(P).
\end{equation}
By \eqref{eq:G-residues} and \eqref{eq:F-character}, the residue of $F_\chi(P)$ at each
$L_0\in H\setminus\{O\}$ is $\chi(L_0)$. At $O$ we have
\[
 \Res_{P=O}F_\chi(P)
 =-\sum_{L_0\in H\setminus\{O\}}\chi(L_0)
 =-\sum_{L_0\in H}\chi(L_0)+\chi(O)
 =1,
\]
where we used $\chi(O)=1$ and
\[
 \frac18\sum_{L_0\in H}\chi(L_0)
 =\frac18\sum_{L_0\in H}
 \chi_{00}(L_0)^{-1}\chi(L_0)=0,
\]
which follows from \eqref{eq:character-orthogonality}
by taking one character to be the trivial character $\chi_{00}$
and the other to be the nontrivial character $\chi$.
Thus $F_\chi(P)$ has only simple poles at the points of $H$, with
\begin{equation}\label{eq:F-character-residues}
 \Res_{P=L_0}F_\chi(P)=\chi(L_0),\qquad L_0\in H.
\end{equation}
The function $F_\chi(P)$ has the required poles and residues, but
it does not necessarily satisfy the transformation law
\eqref{eq:motiv-character}. To obtain a function satisfying this
transformation law while preserving the poles and residues, we use
an averaging operator.

Let $\mathcal M(E_t)$ denote the space of meromorphic functions on
$E_t$. The group $H$ acts on $\mathcal M(E_t)$ by translations
\[
 F(P)\longmapsto F(P+L_0),\qquad L_0\in H.
\]
We project $F_\chi$ onto the simultaneous eigenspace
\[
 \mathcal M_\chi(E_t)=\{F\in\mathcal M(E_t):
 F(P+L_0)=\chi(L_0)F(P)\ \text{for all }L_0\in H\}.
\]
For this purpose, we define
\begin{equation}\label{eq:faverage}
 f_\chi(P)=\frac18\sum_{H_0\in H}\chi(H_0)^{-1}F_\chi(P+H_0).
\end{equation}
Changing $H_0$ to $H_1=H_0+L_0$ in \eqref{eq:faverage} and using
$\chi(H_0)^{-1}=\chi(H_1)^{-1}\chi(L_0)$, we obtain
\begin{align*}
 f_\chi(P+L_0)
 &=\frac18\sum_{H_0\in H}\chi(H_0)^{-1}F_\chi(P+L_0+H_0)
 =\frac{\chi(L_0)}8\sum_{H_1\in H}\chi(H_1)^{-1}F_\chi(P+H_1)\\
 &=\chi(L_0)f_\chi(P).
\end{align*}

Since $H$ is a subgroup, each translated function $F_\chi(P+H_0)$
has only simple poles in $H$. By \eqref{eq:residue-translation} and
\eqref{eq:F-character-residues}, we have
\[
 \Res_{P=L_0}F_\chi(P+H_0)
 =\Res_{P=L_0+H_0}F_\chi(P)=\chi(L_0+H_0),\qquad L_0,H_0\in H.
\]
Using this identity in \eqref{eq:faverage} and
$\chi(L_0+H_0)=\chi(L_0)\chi(H_0)$, we obtain
\begin{equation}\label{eq:f-character-residues}
\begin{aligned}
 \Res_{P=L_0}f_\chi(P)
 &=\frac18\sum_{H_0\in H}\chi(H_0)^{-1}\chi(L_0+H_0)
 =\frac18\sum_{H_0\in H}\chi(L_0)=\chi(L_0).
\end{aligned}
\end{equation}
Since both $f_\chi(P)$ and $F_\chi(P)$ have only simple poles
at the points of $H$, it follows from
\eqref{eq:F-character-residues} and
\eqref{eq:f-character-residues} that they have identical
principal parts at all their poles. Their difference is holomorphic on the compact
connected curve $E_t$ and hence constant. Writing
$f_{gh}(P)=f_{\chi_{gh}}(P)$ and denoting the constant
$F_{\chi_{gh}}(P)-f_{gh}(P)$ by $c_{gh}$, we have the decomposition
\[
 F_{\chi_{gh}}(P)=f_{gh}(P)+c_{gh},\qquad
 f_{gh}\in\mathcal M_{\chi_{gh}}(E_t),\quad
 c_{gh}\in\mathcal M_{\chi_{00}}(E_t).
\]
Since $c_{gh}$ is constant, it is invariant under translations
by elements of $H$ and hence belongs to
$\mathcal M_{\chi_{00}}(E_t)$.
Thus $c_{gh}$ can be obtained by projecting $F_{\chi_{gh}}$
onto $\mathcal M_{\chi_{00}}(E_t)$. Indeed,
using the transformation law of $f_{gh}$ and
$\sum_{H_0\in H}\chi_{gh}(H_0)=0$ for $(g,h)\ne(0,0)$ from
\eqref{eq:character-orthogonality}, we obtain
\begin{align*}
 \frac18\sum_{H_0\in H}F_{\chi_{gh}}(P+H_0)
 &=\frac18\sum_{H_0\in H}
 \bigl(\chi_{gh}(H_0)f_{gh}(P)+c_{gh}\bigr)
 =c_{gh}.
\end{align*}
The projection onto $\mathcal M_{\chi_{gh}}(E_t)$ is therefore
obtained by subtracting this constant component. From
\eqref{eq:G-function} and \eqref{eq:F-character}, we obtain
\begin{equation}\label{eq:char}
 f_{gh}(P)=\sum_{L_0\in H\setminus\{O\}}\chi_{gh}(L_0)
 \frac{y(P)+y(L_0)}{x(P)-x(L_0)}-c_{gh}.
\end{equation}

To verify the graded skew symmetry of the classical $r$-matrix,
we establish the following identity for $f_{gh}$ using its uniqueness.

\begin{lem}\label{lem:char}
For $(g,h)\ne(0,0)$, the function $f_{gh}$ in \eqref{eq:char} has
simple poles at the points of $H$ and no other poles, with residue
$\chi_{gh}(L_0)$ at each $L_0\in H$. It is the unique meromorphic function
on $E_t$ with these poles and residues satisfying the first identity below.
Moreover,
\begin{equation}\label{eq:automorphy}
 f_{gh}(P+L_0)=\chi_{gh}(L_0)f_{gh}(P),\qquad
 f_{gh}(-P)=-f_{-g,-h}(P),
\end{equation}
where $L_0\in H$ and the indices are taken modulo $4$ and $2$, respectively.
\end{lem}
\begin{proof}
The statements concerning the poles follow from the construction
\eqref{eq:faverage}, the residues are given by
\eqref{eq:f-character-residues}, and the first identity in
\eqref{eq:automorphy} was proved above.

We first show uniqueness. The difference of two meromorphic functions
on $E_t$ with the prescribed simple poles and residues is holomorphic
on $E_t$ and hence constant. If both functions satisfy the first identity
in \eqref{eq:automorphy}, their difference $C$ satisfies
\[
 C=\chi_{gh}(L_0)C,\qquad L_0\in H.
\]
Since $\chi_{gh}$ is nontrivial, we have $C=0$.

To prove the second identity, we show that $-f_{-g,-h}(-P)$ has the
same poles, residues and transformation law as $f_{gh}(P)$.
Let $z_0$ be such that $P(z_0)=L_0\in H$.
By \eqref{eq:residue-convention} and \eqref{eq:f-character-residues},
the Laurent expansion of
$f_{-g,-h}$ at $P(-z_0)=-L_0$ is
\[
 f_{-g,-h}(P(-z_0+\delta))
 =\frac{\chi_{-g,-h}(-L_0)}{\delta}+O(1)
\]
as $\delta\to0$.
Setting $\delta=-\epsilon$ and using \eqref{eq:inverse-character},
we obtain, as $\epsilon\to0$,
\begin{align*}
 -f_{-g,-h}(P(-z_0-\epsilon))
 &=\frac{\chi_{-g,-h}(-L_0)}{\epsilon}+O(1)
 =\frac{\chi_{gh}(L_0)}{\epsilon}+O(1).
\end{align*}
Thus $-f_{-g,-h}(-P)$ has a simple pole at each $L_0\in H$ with
residue $\chi_{gh}(L_0)$ and no other poles, since $H=-H$.
Moreover, by \eqref{eq:inverse-character} and the first identity in
\eqref{eq:automorphy},
\begin{align*}
 -f_{-g,-h}(-P-L_0)
 &=-\chi_{-g,-h}(-L_0)f_{-g,-h}(-P)
 =\chi_{gh}(L_0)(-f_{-g,-h}(-P)).
\end{align*}
By uniqueness, we conclude that
$f_{gh}(P)=-f_{-g,-h}(-P)$, which proves the second identity.
\end{proof}

We now determine the constants $c_{gh}$ in \eqref{eq:char}.
Instead of evaluating the average over $H$ directly, we use the
transformation law of $f_{gh}$ for a suitable $L_0\in H$.
Substituting $f_{gh}(P)=F_{\chi_{gh}}(P)-c_{gh}$ into the first
identity in \eqref{eq:automorphy}, we obtain
\begin{equation}\label{eq:character-constant}
 F_{\chi_{gh}}(P+L_0)-\chi_{gh}(L_0)F_{\chi_{gh}}(P)
 =(1-\chi_{gh}(L_0))c_{gh}.
\end{equation}
By \eqref{eq:character-definition}, we have
$\chi_{gh}(T)=(\sqrt{-1})^g$ and $\chi_{gh}(S)=(-1)^h$.
Thus, for $(g,h)\ne(0,0)$, we can choose $L_0=T$ or $S$
such that $\chi_{gh}(L_0)\ne1$.
Choose $z_0$ such that $P(z_0)=L_0$ and $\chi_{gh}(L_0)\ne1$.
The expansion $G_{L_0}(P(z))=-z^{-1}+O(z)$ at $O$ and
\eqref{eq:F-character} give, as $\epsilon\to0$,
\[
 F_{\chi_{gh}}(P(\epsilon))=\frac1\epsilon+O(\epsilon).
\]
By \eqref{eq:uniformization-addition}, we have
$P(\epsilon)+L_0=P(z_0+\epsilon)$. Putting $P=P(\epsilon)$ in
\eqref{eq:character-constant} and using the above expansion, we obtain
\begin{equation}\label{eq:F-local-expansion}
 F_{\chi_{gh}}(P(z_0+\epsilon))
 =\frac{\chi_{gh}(L_0)}{\epsilon}
  +(1-\chi_{gh}(L_0))c_{gh}+O(\epsilon).
\end{equation}
This shows that $c_{gh}$ can be obtained by dividing the constant term of this Laurent
expansion by $1-\chi_{gh}(L_0)$.

As an example, we compute $c_{10}$.
By \eqref{eq:F-character}, we have
\begin{align*}
 F_{\chi_{10}}(P)
 ={}&\chi_{10}(S)G_S(P)
 +\chi_{10}(2T)G_{2T}(P)
 +\chi_{10}(2T+S)G_{2T+S}(P)
 +\chi_{10}(T)G_T(P) \\
 &
 +\chi_{10}(3T)G_{3T}(P)
 +\chi_{10}(T+S)G_{T+S}(P)
 +\chi_{10}(3T+S)G_{3T+S}(P).
\end{align*}
Using \eqref{eq:G-function} and the coordinates and character
values in Tables~\ref{tab:torsion} and \ref{tab:characters},
we obtain
\begin{align*}
 \chi_{10}(S)G_S(P)
 &=\frac{y(P)}{x(P)+1},\\
 \chi_{10}(2T)G_{2T}(P)
 &=-\frac{y(P)}{x(P)},\\
 \chi_{10}(2T+S)G_{2T+S}(P)
 &=-\frac{y(P)}{x(P)+t^2},\\
 \chi_{10}(T)G_T(P)
 &=\sqrt{-1}\frac{y(P)+t(t+1)}{x(P)-t},\\
 \chi_{10}(3T)G_{3T}(P)
 &=-\sqrt{-1}\frac{y(P)-t(t+1)}{x(P)-t},\\
 \chi_{10}(T+S)G_{T+S}(P)
 &=\sqrt{-1}\frac{y(P)+t(t-1)}{x(P)+t},\\
 \chi_{10}(3T+S)G_{3T+S}(P)
 &=-\sqrt{-1}\frac{y(P)-t(t-1)}{x(P)+t}.
\end{align*}
Let $z_T$ be such that $P(z_T)=T$.
To compute the constant term in the Laurent expansion of
$F_{\chi_{10}}(P(z_T+\epsilon))$, we distinguish three cases
according to the behavior of $G_{L_0}$ at $T$.

For $L_0=T$, using \eqref{eq:G-local-expansion}, we have
\[
 \chi_{10}(T)G_T(P(z_T+\epsilon))
 =\frac{\sqrt{-1}}{\epsilon}+O(\epsilon).
\]
Thus this term has zero constant term.

For $L_0=3T=-T$, using \eqref{eq:G-opposite-point}, we have
\[
 \chi_{10}(3T)G_{3T}(T)
 =-\sqrt{-1}\frac{W'(t)}{2t(t+1)}
 =-\sqrt{-1}(t+1),
\]
where we used $W'(t)=2t(t+1)^2$ by \eqref{eq:W}.

For the remaining five points, $G_{L_0}$ is regular at $T$
and can be evaluated directly using \eqref{eq:G-function}
and the coordinates and character values in
Tables~\ref{tab:torsion} and \ref{tab:characters}.
For example, for $L_0=S$ we have
\[
 \chi_{10}(S)G_S(T)
 =\frac{y(T)+y(S)}{x(T)-x(S)}
 =\frac{t(t+1)}{t+1}=t.
\]
Similarly, we obtain
\begin{align*}
 \chi_{10}(2T)G_{2T}(T)&=-(t+1), \ \ \
 \chi_{10}(2T+S)G_{2T+S}(T)=-1,\\
 \chi_{10}(T+S)G_{T+S}(T)&=\sqrt{-1}t, \ \ \
 \chi_{10}(3T+S)G_{3T+S}(T)=-\sqrt{-1}.
\end{align*}
Adding the contributions from all seven points, we obtain
\[
 F_{\chi_{10}}(P(z_T+\epsilon))
 =\frac{\sqrt{-1}}{\epsilon}-2-2\sqrt{-1}+O(\epsilon).
\]
Comparing the constant term with \eqref{eq:F-local-expansion}
for $(g,h)=(1,0)$ and $L_0=T$, we obtain
\[
 (1-\sqrt{-1})c_{10}=-2-2\sqrt{-1},\qquad c_{10}=-2\sqrt{-1}.
\]
More generally, by computing the constant term at $T$
in the same way, we obtain
\begin{equation*}
\begin{aligned}
 (1-(\sqrt{-1})^g)c_{gh}
 =(1+(\sqrt{-1})^g)
 \bigl((t+1)(-1)^g+(-1)^h(t+(-1)^g)\bigr).
\end{aligned}
\end{equation*}
for $c_{gh}$ when $g\ne0$.
As for the case $(g,h)=(0,1)$,
computing the constant term at $S$ in the same way gives $c_{01}=0$.
Thus we have
\begin{equation}\label{eq:character-constants}
\begin{array}{c|rrrrrrr}
(g,h)&(0,1)&(1,0)&(1,1)&(2,0)&(2,1)&(3,0)&(3,1)\\\hline
c_{gh}&0&-2\sqrt{-1}&-2\sqrt{-1}t&0&0&2\sqrt{-1}&2\sqrt{-1}t
\end{array}
\end{equation}

\subsection{The classical $r$-matrix}\label{subsec:charweights}
Using the functions $f_{gh}(P)$ constructed in
Subsection~\ref{subsec:charconstruction} and the components $\Omega_{gh}$
of the Casimir tensor in \eqref{eq:projection}, we define
\begin{equation}\label{eq:kernel}
 r(P)=\sum_{(g,h)\ne(0,0)}f_{gh}(P)\Omega_{gh},\qquad r(z)=r(P(z)).
\end{equation}
We compute the matrix elements of $r(z)$ explicitly and show that
$r(z)$ satisfies the classical Yang--Baxter equation \eqref{eq:CYBE}.

To determine the matrix elements of $r(z)$, we first establish
the relation between $f_{gh}(P(z))$ and the functions in
\eqref{eq:jacobiweights}.

\begin{lem}
The functions $f_{gh}(P(z))$ in \eqref{eq:char} can be expressed
in terms of the functions in \eqref{eq:jacobiweights} as follows:
\begin{equation}\label{eq:char-weight-map}
\begin{aligned}
 f_{20}(P(z))&=a(z),\\
 f_{01}(P(z))&=b(z)-\ell(z),&\qquad f_{21}(P(z))&=b(z)+\ell(z),\\
 f_{10}(P(z))&=c(z)-\sqrt{-1}m(z),& f_{30}(P(z))&=c(z)+\sqrt{-1}m(z),\\
 f_{11}(P(z))&=e(z)-\sqrt{-1}n(z),& f_{31}(P(z))&=e(z)+\sqrt{-1}n(z).
\end{aligned}
\end{equation}
\end{lem}
\begin{proof}
We evaluate \eqref{eq:char} using the coordinates and character
values in Tables~\ref{tab:torsion} and \ref{tab:characters}
and the values of $c_{gh}$ in \eqref{eq:character-constants}.
In the following calculation, write $x=x(z)$ and $y=y(z)$.
Substituting the coordinates of the seven points
$T,2T,3T,S,T+S,2T+S,3T+S$ and the corresponding character values
into \eqref{eq:char}, we obtain
\begin{align}
 f_{gh}(P(z))
 ={}&\sum_{L_0\in H\setminus\{O\}}
 \chi_{gh}(L_0)\frac{y+y(L_0)}{x-x(L_0)}-c_{gh}\notag\\
 ={}&(\sqrt{-1})^g\frac{y+t(t+1)}{x-t}
 +(-1)^g\frac{y}{x}
 +(\sqrt{-1})^{3g}\frac{y-t(t+1)}{x-t}
 +(-1)^h\frac{y}{x+1} \notag \\
 &+(-1)^h(\sqrt{-1})^g\frac{y+t(t-1)}{x+t}
 +(-1)^{g+h}\frac{y}{x+t^2}
 +(-1)^h(\sqrt{-1})^{3g}\frac{y-t(t-1)}{x+t}
 -c_{gh}\notag\\
 ={}&\frac{(-1)^h y}{x+1}
 +(-1)^g\left(\frac{y}{x}+\frac{(-1)^h y}{x+t^2}\right)\notag\\
 &+\frac{((\sqrt{-1})^g+(\sqrt{-1})^{3g})y
 +((\sqrt{-1})^g-(\sqrt{-1})^{3g})t(t+1)}{x-t}\notag\\
 &+(-1)^h\frac{((\sqrt{-1})^g+(\sqrt{-1})^{3g})y
 +((\sqrt{-1})^g-(\sqrt{-1})^{3g})t(t-1)}{x+t}
 -c_{gh}.
 \label{eq:fgrouped}
\end{align}
Substituting $(g,h)=(2,0)$ into \eqref{eq:fgrouped} and using
\eqref{eq:weights} and \eqref{eq:character-constants}, we obtain
\begin{align*}
 f_{20}(P(z))
 &=y\left(\frac1{x+1}+\frac1x+\frac1{x+t^2}
 -\frac2{x-t}-\frac2{x+t}\right)\\
 &=-\frac{y(x^2+2t^2x+t^2)(x^2+2x+t^2)}
 {W(x)(x^2-t^2)}=a(z).
\end{align*}
Similarly, substituting $(g,h)=(0,1),(2,1)$ gives
\begin{align*}
 f_{01}(P(z))
 &=y\left(\frac1x-\frac1{x+1}-\frac1{x+t^2}\right)
 +2y\left(\frac1{x-t}-\frac1{x+t}\right)\\
 &=-\frac{y(x^2-t^2)}{W(x)}
 +\frac{4ty}{x^2-t^2}=b(z)-\ell(z),\\
 f_{21}(P(z))
 &=y\left(\frac1x-\frac1{x+1}-\frac1{x+t^2}\right)
 -2y\left(\frac1{x-t}-\frac1{x+t}\right)\\
 &=-\frac{y(x^2-t^2)}{W(x)}
 -\frac{4ty}{x^2-t^2}=b(z)+\ell(z).
\end{align*}
For $(g,h)=(1,0),(3,0)$, we have
\begin{align*}
 f_{10}(P(z))
 &=y\left(\frac1{x+1}-\frac1x-\frac1{x+t^2}\right)
 +2\sqrt{-1}\left(1+\frac{t(t+1)}{x-t}
 +\frac{t(t-1)}{x+t}\right)\\
 &=-\frac{y(x^2+2x+t^2)}{W(x)}
 +\frac{2\sqrt{-1}(x^2+2t^2x+t^2)}{x^2-t^2}
 =c(z)-\sqrt{-1}m(z),\\
 f_{30}(P(z))
 &=y\left(\frac1{x+1}-\frac1x-\frac1{x+t^2}\right)
 -2\sqrt{-1}\left(1+\frac{t(t+1)}{x-t}
 +\frac{t(t-1)}{x+t}\right)\\
 &=-\frac{y(x^2+2x+t^2)}{W(x)}
 -\frac{2\sqrt{-1}(x^2+2t^2x+t^2)}{x^2-t^2}
 =c(z)+\sqrt{-1}m(z).
\end{align*}
Finally, for $(g,h)=(1,1),(3,1)$, we have
\begin{align*}
 f_{11}(P(z))
 &=y\left(-\frac1{x+1}-\frac1x+\frac1{x+t^2}\right)
 +2\sqrt{-1}\left(t+\frac{t(t+1)}{x-t}
 -\frac{t(t-1)}{x+t}\right)\\
 &=-\frac{y(x^2+2t^2x+t^2)}{W(x)}
 +\frac{2\sqrt{-1}t(x^2+2x+t^2)}{x^2-t^2}
 =e(z)-\sqrt{-1}n(z),\\
 f_{31}(P(z))
 &=y\left(-\frac1{x+1}-\frac1x+\frac1{x+t^2}\right)
 -2\sqrt{-1}\left(t+\frac{t(t+1)}{x-t}
 -\frac{t(t-1)}{x+t}\right)\\
 &=-\frac{y(x^2+2t^2x+t^2)}{W(x)}
 -\frac{2\sqrt{-1}t(x^2+2x+t^2)}{x^2-t^2}
 =e(z)+\sqrt{-1}n(z).
\end{align*}
\end{proof}

\begin{prop}\label{prop:classical}
The $r$-matrix defined by \eqref{eq:kernel} satisfies
the classical Yang--Baxter equation \eqref{eq:CYBE}
and the graded skew symmetry
\[
 r_{21}(-P)=-r_{12}(P).
\]
The nonzero matrix elements of $r(z)$ are given by
\begin{equation}\label{eq:r-diagonal}
\begin{aligned}
 [r(z)]_{0,0}^{0,0}&=a(z),&\quad [r(z)]_{1,1}^{1,1}&=a(z), &\quad [r(z)]_{2,2}^{2,2}&=-a(z),&\quad [r(z)]_{3,3}^{3,3}&=-a(z).
\end{aligned}
\end{equation}

\begin{equation}\label{eq:r-exchange}
\begin{aligned}
 [r(z)]_{0,1}^{1,0}&=b(z),&\quad [r(z)]_{1,0}^{0,1}&=b(z), &\quad [r(z)]_{2,3}^{3,2}&=-b(z),&\quad [r(z)]_{3,2}^{2,3}&=-b(z),\\[2pt]
 [r(z)]_{0,2}^{2,0}&=c(z),&\quad [r(z)]_{2,0}^{0,2}&=c(z), &\quad [r(z)]_{1,3}^{3,1}&=c(z),&\quad [r(z)]_{3,1}^{1,3}&=c(z),\\[2pt]
 [r(z)]_{0,3}^{3,0}&=e(z),&\quad [r(z)]_{3,0}^{0,3}&=e(z), &\quad [r(z)]_{1,2}^{2,1}&=e(z),&\quad [r(z)]_{2,1}^{1,2}&=e(z).
\end{aligned}
\end{equation}

\begin{equation}\label{eq:r-conversion}
\begin{aligned}
 [r(z)]_{0,0}^{1,1}&=\ell(z),&\quad [r(z)]_{1,1}^{0,0}&=\ell(z), &\quad [r(z)]_{2,2}^{3,3}&=-\ell(z),&\quad [r(z)]_{3,3}^{2,2}&=-\ell(z),\\[2pt]
 [r(z)]_{0,0}^{2,2}&=-m(z),&\quad [r(z)]_{2,2}^{0,0}&=m(z), &\quad [r(z)]_{1,1}^{3,3}&=-m(z),&\quad [r(z)]_{3,3}^{1,1}&=m(z),\\[2pt]
 [r(z)]_{0,0}^{3,3}&=-n(z),&\quad [r(z)]_{3,3}^{0,0}&=n(z), &\quad [r(z)]_{1,1}^{2,2}&=-n(z),&\quad [r(z)]_{2,2}^{1,1}&=n(z).
\end{aligned}
\end{equation}

All other matrix elements vanish.
\end{prop}
\begin{proof}
We first compute the matrix elements of $r(z)$. Substituting
\eqref{eq:casimir} and \eqref{eq:projection} into \eqref{eq:kernel},
we obtain
\[
 r(z)=\sum_{i,j=0}^3(-1)^{p_j}
 \left(\sum_{(g,h)\ne(0,0)}f_{gh}(P(z))\mathcal P_{gh}(E_{ij})\right)
 \otimes E_{ji}.
\]
Recall that $p_0=p_1=0$, $p_2=p_3=1$, $s_0=s_2=1$ and $s_1=s_3=-1$.
Using Table~\ref{tab:eigenspaces} and \eqref{eq:char-weight-map},
we compute the action of
$\sum_{(g,h)\ne(0,0)}f_{gh}(P(z))\mathcal P_{gh}$
on the matrix units as follows:
\[
\sum_{(g,h)\ne(0,0)}f_{gh}(P(z))\mathcal P_{gh}(E_{ij})=
\begin{cases}
 a(z)E_{ii},& i=j,\\
 b(z)E_{ij}+\ell(z)E_{ji},& i\ne j,\ p_i=p_j,\\
 c(z)E_{ij}+(-1)^{p_i}m(z)E_{ji},& p_i\ne p_j,\ s_i=s_j,\\
 e(z)E_{ij}+(-1)^{p_i}n(z)E_{ji},& p_i\ne p_j,\ s_i\ne s_j.
\end{cases}
\]
Indeed, for $i\ne j$ and $p_i=p_j$, we see from
Table~\ref{tab:eigenspaces} that
$E_{ij}+E_{ji}$ and $E_{ij}-E_{ji}$ belong to
$\mathfrak g_{21}$ and $\mathfrak g_{01}$, respectively. Decomposing
$E_{ij}$ into these vectors and using \eqref{eq:char-weight-map}, we obtain
\begin{align*}
 \sum_{(g,h)\ne(0,0)}f_{gh}(P(z))\mathcal P_{gh}(E_{ij})
 &=\frac{f_{21}(P(z))}{2}(E_{ij}+E_{ji})
 +\frac{f_{01}(P(z))}{2}(E_{ij}-E_{ji})\\
 &=\frac{f_{21}(P(z))+f_{01}(P(z))}{2}E_{ij}
 +\frac{f_{21}(P(z))-f_{01}(P(z))}{2}E_{ji}\\
 &=b(z)E_{ij}+\ell(z)E_{ji}.
\end{align*}
For $p_i\ne p_j$, choose $h=0$ if $s_i=s_j$ and $h=1$ otherwise.
From Table~\ref{tab:eigenspaces}, we see that the vectors
$E_{ij}+(-1)^{p_i}\sqrt{-1}E_{ji}$ and
$E_{ij}-(-1)^{p_i}\sqrt{-1}E_{ji}$ belong to
$\mathfrak g_{1h}$ and $\mathfrak g_{3h}$, respectively. Hence
\begin{align*}
 &\sum_{(g',h')\ne(0,0)}f_{g'h'}(P(z))\mathcal P_{g'h'}(E_{ij})\\
 &\quad=\frac{f_{1h}(P(z))+f_{3h}(P(z))}{2}E_{ij}
 +\frac{(-1)^{p_i}\sqrt{-1}(f_{1h}(P(z))-f_{3h}(P(z)))}{2}E_{ji}.
\end{align*}
By \eqref{eq:char-weight-map}, we have
\begin{align*}
 \frac{f_{10}(P(z))+f_{30}(P(z))}{2}&=c(z),&\qquad
 \frac{\sqrt{-1}(f_{10}(P(z))-f_{30}(P(z)))}{2}&=m(z),\\
 \frac{f_{11}(P(z))+f_{31}(P(z))}{2}&=e(z),&\qquad
 \frac{\sqrt{-1}(f_{11}(P(z))-f_{31}(P(z)))}{2}&=n(z).
\end{align*}
Substituting these identities gives the two cases with $p_i\ne p_j$.
For $i=j$, Table~\ref{tab:eigenspaces} shows that
$E_{ii}\in\mathfrak g_{20}$, so only the term with
$(g,h)=(2,0)$ contributes, giving $f_{20}(P(z))E_{ii}=a(z)E_{ii}$
by \eqref{eq:char-weight-map}.

To compute the matrix elements of $r(z)$, we use the graded tensor product:
\begin{align*}
 (-1)^{p_j}(E_{ij}\otimes E_{ji})|j,i\rangle
 &=(-1)^{p_i p_j}|i,j\rangle,\\
 (-1)^{p_j}(E_{ji}\otimes E_{ji})|i,i\rangle
 &=(-1)^{p_j+(p_i+p_j)p_i}|j,j\rangle.
\end{align*}
For $p_i\ne p_j$, the factor $(-1)^{p_i}$ in the coefficient of $E_{ji}$
combines with the sign in the second identity to give
$
 (-1)^{p_i+p_j+(p_i+p_j)p_i}=(-1)^{p_j}.
$
For example, for $(i,j)=(0,2)$ we have $p_0=0$, $p_2=1$ and $s_0=s_2$.
The corresponding term in the sum defining $r(z)$ is
\[
 (-1)^{p_2}\bigl(c(z)E_{02}+m(z)E_{20}\bigr)\otimes E_{20}
 =-c(z)E_{02}\otimes E_{20}-m(z)E_{20}\otimes E_{20}.
\]
Acting on $|0,0\rangle$, we have
\[
 \bigl(-c(z)E_{02}\otimes E_{20}
       -m(z)E_{20}\otimes E_{20}\bigr)|0,0\rangle
 =-m(z)|2,2\rangle.
\]
Since there are no other contributions to this matrix element,
we obtain
\[
 [r(z)]_{0,0}^{2,2}=\langle 2,2|r(z)|0,0\rangle=-m(z).
\]
The other matrix elements are computed in the same way,
giving \eqref{eq:r-diagonal}--\eqref{eq:r-conversion}.
All the remaining matrix elements vanish.

We next verify the conditions of
Proposition~\ref{prop:cybecriterion}
to prove the classical Yang--Baxter equation
and the graded skew symmetry of $r(P)$.
Each term $E_{ij}\otimes E_{ji}$ in the Casimir tensor
\eqref{eq:casimir} has parity $2(p_i+p_j)=0$ modulo $2$, so $\Omega$
is even. Since $\alpha$ and $\beta$ preserve parity, the projections
\eqref{eq:eigenspace-projection} preserve parity, and hence each
$\Omega_{gh}=(\mathcal P_{gh}\otimes1)\Omega$ and $r(P)$ are even.

By Lemma~\ref{lem:char}, the poles of each $f_{gh}(P)$ are simple
and lie in $H$, and $\Res_{P=O}f_{gh}(P)=\chi_{gh}(O)=1$.
Therefore, by \eqref{eq:kernel}, the poles of $r(P)$ are at most simple
and lie in $H$, and
\begin{align*}
 \Res_{P=O}r(P)
 &=\sum_{(g,h)\ne(0,0)}(\Res_{P=O}f_{gh}(P))\Omega_{gh}
 =\sum_{(g,h)\ne(0,0)}\Omega_{gh}=\Omega,
\end{align*}
where we used \eqref{eq:projection} and $\Omega_{00}=0$.

To prove the graded skew symmetry of $r(P)$, we first determine
how the components $\Omega_{gh}$ transform under $\tau_g$.
By \eqref{eq:casimir} and \eqref{eq:graded-interchange},
\begin{align*}
 \tau_g(\Omega)
 &=\sum_{i,j=0}^3(-1)^{p_j+(p_i+p_j)^2}E_{ji}\otimes E_{ij}
 =\sum_{i,j=0}^3(-1)^{p_i}E_{ji}\otimes E_{ij}=\Omega.
\end{align*}
Since $\mathcal P_{gh}$ is even, \eqref{eq:projection} gives
\begin{align*}
 \tau_g(\Omega_{gh})
 &=(1\otimes\mathcal P_{gh})\tau_g(\Omega)
 =(1\otimes\mathcal P_{gh})\Omega
 =\Omega_{-g,-h},
\end{align*}
where the last equality follows from \eqref{eq:projection} and
\eqref{eq:casimir-eigenspace-pairing}.
Using this identity and the second identity in \eqref{eq:automorphy}
in \eqref{eq:kernel}, we obtain
\begin{align*}
 r_{21}(-P)
 &=\sum_{(g,h)\ne(0,0)}f_{gh}(-P)\tau_g(\Omega_{gh})
 =-\sum_{(g,h)\ne(0,0)}f_{-g,-h}(P)\Omega_{-g,-h}
 =-\sum_{(g,h)\ne(0,0)}f_{gh}(P)\Omega_{gh} \nonumber \\
 &=-r_{12}(P),
\end{align*}
where we replaced $(g,h)$ by $(-g,-h)$ in the last sum.

Finally, the first identity in \eqref{eq:automorphy} is precisely
\eqref{eq:motiv-character}, so the transformation law \eqref{eq:rcovariance}
follows by the calculation in Subsection~\ref{subsec:fourierprelim}.
As shown in Subsection~\ref{subsec:fourierprelim}, $\sigma_{L_0}$
preserves the supertrace form and $\mathfrak g^H=0$.
All the conditions of Proposition~\ref{prop:cybecriterion} are thus
satisfied, and $r(z)$ satisfies \eqref{eq:CYBE}.
\end{proof}

\section{Quantization and proof of the quantum Yang--Baxter equation}\label{sec:proof}
In this section, we study how to construct the quantum $R$-matrix
from the classical $r$-matrix obtained in Section~\ref{sec:classical}.
A quadratic identity for the classical $r$-matrix plays an important
role in this construction.
We then prove that the resulting quantum $R$-matrix satisfies
the quantum Yang--Baxter equation \eqref{eq:YBE-additive}.

\subsection{A quadratic identity for the classical $r$-matrix}
Using the matrix elements of $r(z)$ in
\eqref{eq:r-diagonal}--\eqref{eq:r-conversion}, we establish a
quadratic identity for $r(P)$.
\begin{prop}\label{prop:square}
There exist a scalar meromorphic function $B(P)$ on $E_t$ and a
constant diagonal matrix $M$ such that
\begin{equation}\label{eq:r2}
 r(P)^2=B(P)I+M,\qquad [M,r(P)]=0.
\end{equation}
Moreover, $M$ has exactly three distinct eigenvalues.
\end{prop}
\begin{proof}
By \eqref{eq:r-diagonal}--\eqref{eq:r-conversion}, $r(z)$ preserves
\[
 \operatorname{span}\{|0,0\rangle,|1,1\rangle,|2,2\rangle,|3,3\rangle\}
 \quad\text{and}\quad
 \operatorname{span}\{|i,j\rangle,|j,i\rangle\},\quad 0\le i<j\le3.
\]
These seven subspaces give a direct sum decomposition of $V\otimes V$.
On each two-dimensional subspace
$\operatorname{span}\{|i,j\rangle,|j,i\rangle\}$ with $i<j$,
it follows from \eqref{eq:r-exchange} that $r(z)^2$ acts as
scalar multiplication by
\[
 \begin{cases}
 b(z)^2,&(i,j)=(0,1),(2,3),\\
 c(z)^2,&(i,j)=(0,2),(1,3),\\
 e(z)^2,&(i,j)=(0,3),(1,2).
 \end{cases}
\]
On the four-dimensional subspace, take the ordered basis
$|0,0\rangle,|1,1\rangle,|2,2\rangle,|3,3\rangle$.
By \eqref{eq:r-diagonal} and \eqref{eq:r-conversion}, the square of
the matrix of $r(z)$ restricted to this subspace is
\[
 \begin{pmatrix}
 a(z)&\ell(z)&m(z)&n(z)\\
 \ell(z)&a(z)&n(z)&m(z)\\
 -m(z)&-n(z)&-a(z)&-\ell(z)\\
 -n(z)&-m(z)&-\ell(z)&-a(z)
 \end{pmatrix}^{\!2}
 =
 \begin{pmatrix}
 Q_0(z)&Q_1(z)&0&0\\
 Q_1(z)&Q_0(z)&0&0\\
 0&0&Q_0(z)&Q_1(z)\\
 0&0&Q_1(z)&Q_0(z)
 \end{pmatrix},
\]
where
\[
 Q_0(z)=a(z)^2+\ell(z)^2-m(z)^2-n(z)^2,\qquad
 Q_1(z)=2(a(z)\ell(z)-m(z)n(z)).
\]
By \eqref{eq:weight-identities},
$Q_0(z)=b(z)^2$ and $Q_1(z)=0$. Thus $r(z)^2|i,i\rangle=b(z)^2|i,i\rangle$
for $i=0,1,2,3$.

Thus $r(z)^2$ is diagonal and its diagonal entries are
$b(z)^2$, $c(z)^2$ or $e(z)^2$. Using \eqref{eq:weight-relations},
\[
 c(z)^2=b(z)^2+4,\qquad e(z)^2=b(z)^2+4t^2,
\]
we can write $r(P)^2=B(P)I+M$, where $M$ is a constant diagonal matrix.
Since we have the freedom to add a constant to $B(P)$
and subtract it from the diagonal entries of $M$, we put
\begin{equation}\label{eq:B-definition}
 B(P(z))=b(z)^2+C,
\end{equation}
where $C$ will be chosen in the next subsection
to fix the normalization of the quantum $R$-matrix.
The three eigenvalues of $M=r(P)^2-B(P) I$ are then
\begin{equation}\label{eq:M}
 M_0=-C,\qquad M_1=4-C,\qquad M_2=4t^2-C.
\end{equation}
More explicitly, for $i,j=0,1,2,3$,
\[
 M|i,j\rangle=\begin{cases}
 M_0|i,j\rangle,&p_i=p_j,\\
 M_1|i,j\rangle,&p_i\ne p_j,\ s_i=s_j,\\
 M_2|i,j\rangle,&p_i\ne p_j,\ s_i\ne s_j.
 \end{cases}
\]
Since
\[
 M_0-M_1=-4,\qquad M_0-M_2=-4t^2,\qquad M_1-M_2=4(1-t^2),
\]
the eigenvalues of $M$ are pairwise distinct for $t\notin\{0,1,-1\}$.
Finally, we have
\[
 [M,r(P)]=[r(P)^2-B(P)I,r(P)]=0.
\]
\end{proof}

\subsection{Quantization of the classical $r$-matrix}
We use Proposition~\ref{prop:square} to obtain a candidate
for the quantum $R$-matrix by requiring the unitarity relation.
We also explain the choice of the constant $C$
introduced in the proof of Proposition~\ref{prop:square}.

Recall that the standard trigonometric $R$-matrix for $\mathfrak{sl}_2$
acting on $\C^2\otimes\C^2$ can be written in the form
\[
 R_{\rm trig}(z;\gamma)
 =D_{\rm trig}(\gamma)+\sinh\gamma\,r_{\rm trig}(z),
\]
where
\[
 D_{\rm trig}(\gamma)=\operatorname{diag}(\cosh\gamma,1,1,\cosh\gamma),
 \qquad
 r_{\rm trig}(z)=
 \begin{pmatrix}
 \coth z&0&0&0\\
 0&0&1/\sinh z&0\\
 0&1/\sinh z&0&0\\
 0&0&0&\coth z
 \end{pmatrix}.
\]
Here $\gamma$ is the quantum parameter.
Note that
\[
 r_{\rm trig}(z)^2
 =\frac{1}{\sinh^2 z}I+\operatorname{diag}(1,0,0,1).
\]
The trigonometric $R$-matrix satisfies the unitarity relation
\[
 R_{{\rm trig},12}(z;\gamma)R_{{\rm trig},21}(-z;\gamma)
 =\left(1-\frac{\sinh^2\gamma}{\sinh^2 z}\right)I.
\]
Here the two tensor factors are interchanged by the ordinary permutation.
By analogy with the trigonometric case, we make the ansatz
\begin{equation}\label{eq:finite}
 R(z;\eta,t)=D(\eta,t)+\eta r(z),
\end{equation}
where $D(\eta,t)$ is a diagonal matrix independent of $z$, with
$D(0,t)=I$. We seek $D(\eta,t)$ such that $R(z;\eta,t)$ satisfies
the unitarity relation. Let the diagonal entries of $D(\eta,t)$ be
\begin{equation}\label{eq:D}
 D(\eta,t)|i,j\rangle=d_{ij}(\eta,t)|i,j\rangle,
 \qquad i,j=0,1,2,3.
\end{equation}
We first require
\begin{equation}\label{eq:D-conditions}
 [D(\eta,t),r(z)]=0,\qquad
 \mathsf P_gD(\eta,t)\mathsf P_g=D(\eta,t).
\end{equation}
Since
\[
 \mathsf P_gD(\eta,t)\mathsf P_g|i,j\rangle
 =d_{ji}(\eta,t)|i,j\rangle,
\]
the second condition gives $d_{ij}(\eta,t)=d_{ji}(\eta,t)$.
The matrix elements of the commutator are
\[
 [D(\eta,t)r(z)-r(z)D(\eta,t)]_{i,j}^{k,l}
 =(d_{kl}(\eta,t)-d_{ij}(\eta,t))[r(z)]_{i,j}^{k,l}.
\]
In particular, using the matrix elements $[r(z)]_{0,0}^{1,1}$,
$[r(z)]_{0,0}^{2,2}$ and $[r(z)]_{0,0}^{3,3}$ in
\eqref{eq:r-conversion}, we obtain
\begin{align*}
 (d_{11}(\eta,t)-d_{00}(\eta,t))\ell(z)=
 -(d_{22}(\eta,t)-d_{00}(\eta,t))m(z)=
 -(d_{33}(\eta,t)-d_{00}(\eta,t))n(z)&=0.
\end{align*}
Since $\ell(z)$, $m(z)$ and $n(z)$ are not identically zero,
we have
\[
 d_{00}(\eta,t)=d_{11}(\eta,t)=d_{22}(\eta,t)=d_{33}(\eta,t).
\]
Conversely, these equalities and $d_{ij}(\eta,t)=d_{ji}(\eta,t)$
imply $[D(\eta,t),r(z)]=0$ by
\eqref{eq:r-diagonal}--\eqref{eq:r-conversion}.
Thus there are seven independent diagonal values.
Using the skew symmetry in Proposition~\ref{prop:classical},
\eqref{eq:r2}, \eqref{eq:finite} and \eqref{eq:D-conditions}, we obtain
\begin{align*}
 R_{12}(z)R_{21}(-z)&=(D(\eta,t)+\eta r(z))(D(\eta,t)-\eta r(z))
 =D(\eta,t)^2-\eta^2r(z)^2\\
 &=D(\eta,t)^2-\eta^2M-\eta^2B(P(z))I.
\end{align*}
To make this product a scalar matrix, we require
$D(\eta,t)^2-\eta^2M$ to be scalar. As a normalization, we choose
its scalar value to be $1$, so that
\begin{equation}\label{eq:D-square}
 D(\eta,t)^2=I+\eta^2M.
\end{equation}
Since $M$ has three eigenvalues $M_0,M_1,M_2$,
we take the diagonal entries of $D(\eta,t)$ to be
$d_k$ on the eigenspace of $M$ with eigenvalue $M_k$.
Then
\[
 d_k^2=1+\eta^2M_k,\qquad k=0,1,2.
\]
Using \eqref{eq:M}, we obtain
\[
 d_0^2=1-C\eta^2,\qquad
 d_1^2=1+(4-C)\eta^2,\qquad
 d_2^2=1+(4t^2-C)\eta^2.
\]
The unitarity relation holds for any choice of $C$.
As a further normalization, we choose $C$ so that $d_1^2+d_2^2=2$, which gives
\[
 C=2(1+t^2).
\]
With this choice, we obtain \eqref{eq:roots}.

By the description of the eigenspaces of $M$ in the proof of
Proposition~\ref{prop:square}, we have
\[
 D(\eta,t)|i,j\rangle=
 \begin{cases}
 d_0(\eta,t)|i,j\rangle,&p_i=p_j,\\
 d_1(\eta,t)|i,j\rangle,&p_i\ne p_j,\ s_i=s_j,\\
 d_2(\eta,t)|i,j\rangle,&p_i\ne p_j,\ s_i\ne s_j.
 \end{cases}
\]
Substituting these diagonal entries and the matrix elements
\eqref{eq:r-diagonal}--\eqref{eq:r-conversion}
of $r(z)$ into \eqref{eq:finite}, we obtain
\eqref{eq:diagonalentries}--\eqref{eq:conversionentries}.
We write the $R$-matrix \eqref{eq:finite} as a meromorphic matrix-valued function on $E_t$:
\begin{equation}\label{eq:R-curve}
 R(P)=D(\eta,t)+\eta r(P),\qquad R(z)=R(P(z)).
\end{equation}
Choosing the square-root branches near $\eta=0$ so that $d_k(0,t)=1$,
we have
\begin{equation*}
 R(P)=\sqrt{I+\eta^2M}+\eta r(P)
 =I+\eta r(P)+\frac{\eta^2}{2}M+O(\eta^4).
\end{equation*}
This gives the classical limit \eqref{eq:quantization-normalization}.

We summarize the unitarity relation obtained above as a corollary.
\begin{cor}\label{cor:unit}
For any choice of the signs of $d_0,d_1,d_2$, we have
\begin{equation*}
 R_{12}(P)R_{21}(-P)=(1-\eta^2B(P))I.
\end{equation*}
\end{cor}
\begin{proof}
By the unitarity calculation above and \eqref{eq:R-curve}, the left-hand
side is $D(\eta,t)^2-\eta^2r(P)^2$. By \eqref{eq:r2} and
\eqref{eq:D-square}, this is $(1-\eta^2B(P))I$.
\end{proof}
By \eqref{eq:jacobiweights} and \eqref{eq:B-definition}, $B(P)$ is
nonconstant. Thus $1-\eta^2B(P)$ is not identically zero,
and hence $R(P)$ is generically invertible.
In the next subsection, we prove the quantum Yang--Baxter equation.

\subsection{Proof of Theorem~\ref{th:main}}
As in the proof of Proposition~\ref{prop:cybecriterion},
we use the fact that an elliptic function without poles
is constant.
We fix $t$, $\eta$ and the signs of the three square roots
in \eqref{eq:roots}.
Define the difference between the two sides of
\eqref{eq:YBE-additive} by
\begin{equation}\label{eq:quantum-residual}
\begin{aligned}
 F(z,w)={}&R_{12}(z)R_{13}(z+w)R_{23}(w)
          -R_{23}(w)R_{13}(z+w)R_{12}(z).
\end{aligned}
\end{equation}
We first show that $F(z,w)$ has no poles in $z$ and $w$,
and then show that the resulting constant matrix is zero.
Recall from \eqref{eq:torsion-subgroup} that $H=\langle T,S\rangle$.
The poles of $r(z)$ correspond to the points of $H$ on $E_t$
and are simple.
Fix $w$ with $P(w)\notin H$ and consider $F(z,w)$
as an elliptic function of $z$.
For each $h\in H$, choose $z_h$ with $P(z_h)=h$,
taking $z_O=0$, and put
\begin{equation}\label{eq:residue-Ah}
 A_h=\Res_{z=z_h}(r(z)\,dz).
\end{equation}
By \eqref{eq:R-curve} and \eqref{eq:quantum-residual}, the possible poles
of $F(z,w)$ come from $R_{12}(z)$ and $R_{13}(z+w)$.
They are
\[
 z=z_h,\qquad z=z_h-w\qquad(h\in H),
\]
modulo the period lattice.
Since $H$ is a subgroup and $P(w)\notin H$,
the two sets of possible poles do not intersect.
Hence all the possible poles of $F(z,w)$ are at most simple.

By \eqref{eq:R-curve} and \eqref{eq:residue-Ah}, at $z=z_h+\epsilon$ we have
\[
 R_{12}(z)=\frac{\eta A_{h,12}}{\epsilon}+O(1),\qquad
 R_{13}(z+w)=R_{13}(w+z_h)+O(\epsilon).
\]
Substituting these expansions into \eqref{eq:quantum-residual}, we obtain
\begin{equation}\label{eq:quantum-residue-z}
\begin{aligned}
 &\Res_{z=z_h}(F(z,w)\,dz)
 =\eta\bigl(A_{h,12}R_{13}(w+z_h)R_{23}(w)
 -R_{23}(w)R_{13}(w+z_h)A_{h,12}\bigr).
\end{aligned}
\end{equation}
Similarly, at $z=z_h-w$ we obtain
\begin{equation}\label{eq:quantum-residue-z-shift}
\begin{aligned}
 &\Res_{z=z_h-w}(F(z,w)\,dz)
 =\eta\bigl(R_{12}(z_h-w)A_{h,13}R_{23}(w)
 -R_{23}(w)A_{h,13}R_{12}(z_h-w)\bigr).
\end{aligned}
\end{equation}
We first show that these residues vanish, which implies
that $F(z,w)$ is independent of $z$.
We then consider the poles of $F(z,w)$ in $w$
to show that $F(z,w)$ is also independent of $w$.

As in the proof of Proposition~\ref{prop:cybecriterion},
we use translations to reduce the number of residues
to be examined.
We consider the subgroup
$
 K=\langle 2T,S\rangle=\{O,2T,S,2T+S\}
$
given in \eqref{eq:two-torsion}.
Every element of $H$ can be written as $k$ or $T+k$
for some $k\in K$.
We will show that the vanishing of the residues is
preserved under translations by elements of $K$.
It is then sufficient to consider $O$ and $T$.

For $k=2aT+bS\in K$, where $a,b\in\{0,1\}$,
define $U_k\in\End(V)$ by
\[
 U_k|i\rangle=(-1)^{ap_i}s_i^b|i\rangle.
\]
We have $U_k^2=I_V$.

\begin{lem}\label{lem:quantum-translation}
For $k\in K$, we have
\begin{equation}\label{eq:quantum-translation}
 R(z+z_k)=(U_k\otimes I_V)R(z)(U_k\otimes I_V)
       =(I_V\otimes U_k)R(z)(I_V\otimes U_k).
\end{equation}
Moreover, $R(z)$ commutes with $U_k\otimes U_k$.
Let $U_{k,i}$ denote the operator acting as $U_k$ on the $i$-th
tensor factor and as the identity on the other two tensor factors. Then
\begin{equation}\label{eq:quantum-residual-translation}
\begin{aligned}
 F(z+z_k,w)&=U_{k,1}F(z,w)U_{k,1},\\
 F(z,w+z_k)&=U_{k,3}F(z,w)U_{k,3}.
\end{aligned}
\end{equation}
\end{lem}
\begin{proof}
First, we express $\sigma_k$ as conjugation by $U_k$.
By \eqref{eq:aut-matrix-units} and \eqref{eq:sigma},
\[
 \sigma_k(E_{ij})=\alpha^{2a}\beta^b(E_{ij})
 =(-1)^{a(p_i+p_j)}s_i^bs_j^bE_{ij}.
\]
On the other hand, by the definition of $U_k$,
\[
 U_kE_{ij}U_k=(-1)^{a(p_i+p_j)}s_i^bs_j^bE_{ij}.
\]
Hence $\sigma_k(X)=U_k X U_k$ for all $X\in\mathfrak g$.
The translation formula \eqref{eq:rcovariance}, together with
\eqref{eq:uniformization-addition}, gives
\[
 r(z+z_k)=(\sigma_k\otimes1)r(z)
         =(U_k\otimes I_V)r(z)(U_k\otimes I_V).
\]
Since $D(\eta,t)$ is diagonal and $U_k^2=I_V$, \eqref{eq:finite} gives
\begin{align*}
 (U_k\otimes I_V)R(z)(U_k\otimes I_V)
 &=D(\eta,t)+\eta(U_k\otimes I_V)r(z)(U_k\otimes I_V)\\
 &=D(\eta,t)+\eta r(z+z_k)=R(z+z_k).
\end{align*}

Next, we show that $R(z)$ commutes with $U_k\otimes U_k$.
Since
\[
 (U_k\otimes U_k)|i,j\rangle
 =(-1)^{a(p_i+p_j)}s_i^bs_j^b|i,j\rangle,
\]
we have
\begin{align*}
 &[(U_k\otimes U_k)R(z)-R(z)(U_k\otimes U_k)]_{i,j}^{i',j'}
 =\bigl((-1)^{a(p_{i'}+p_{j'})}s_{i'}^bs_{j'}^b
 -(-1)^{a(p_i+p_j)}s_i^bs_j^b\bigr)
 [R(z)]_{i,j}^{i',j'}.
\end{align*}
By \eqref{eq:diagonalentries}--\eqref{eq:conversionentries},
the right-hand side is zero. Hence
$
 [R(z),U_k\otimes U_k]=0.
$
Using this commutation relation and $U_k^2=I_V$, we find
\begin{align*}
 (U_k\otimes I_V)R(z)(U_k\otimes I_V)
 &=(I_V\otimes U_k)(U_k\otimes U_k)R(z)
              (U_k\otimes U_k)(I_V\otimes U_k)\\
 &=(I_V\otimes U_k)R(z)(I_V\otimes U_k).
\end{align*}
This completes the proof of \eqref{eq:quantum-translation}.

Finally, using \eqref{eq:quantum-translation},
$U_{k,1}^2=I$ and $[U_{k,1},R_{23}(w)]=0$ in
\eqref{eq:quantum-residual}, we obtain
\begin{align*}
 F(z+z_k,w)
 &=U_{k,1}R_{12}(z)R_{13}(z+w)R_{23}(w)U_{k,1}-U_{k,1}R_{23}(w)R_{13}(z+w)R_{12}(z)U_{k,1}\\
 &=U_{k,1}F(z,w)U_{k,1}.
\end{align*}
Similarly, using \eqref{eq:quantum-translation},
$U_{k,3}^2=I$ and $[U_{k,3},R_{12}(z)]=0$, we obtain
$
 F(z,w+z_k)=U_{k,3}F(z,w)U_{k,3}.
$
\end{proof}

By \eqref{eq:quantum-residual-translation}, it suffices
to check the residues at $z=z_h$ and $z=z_h-w$
for $h=O,T$ when $w$ is fixed.
Similarly, when $z$ is fixed, it suffices to check
the residues at $w=z_h$ and $w=z_h-z$ for $h=O,T$.

To simplify the calculation of the residue at $z=z_T$,
we use the unitarity relation in Corollary~\ref{cor:unit}.
For this purpose, recall the automorphism $\alpha$
of $\mathfrak g$ defined in \eqref{eq:aut}.
By \eqref{eq:uniformization-addition}, \eqref{eq:rcovariance}
and \eqref{eq:sigma}, we have
\begin{equation}\label{eq:crossing-translate}
 r(w+z_T)=(\alpha\otimes1)r(w).
\end{equation}
Taking the residue at $w=0$ in \eqref{eq:crossing-translate}
and using \eqref{eq:residue-Ah}, we obtain
\begin{equation}\label{eq:AT-casimir}
 A_T=(\alpha\otimes1)\Omega,
\end{equation}
since the residue of $r(w)\,dw$ at $w=0$ is $\Omega$ by the proof
of Proposition~\ref{prop:classical} and \eqref{eq:residue-convention}.
Using these relations, we prove the following lemma.
\begin{lem}\label{lem:transfer-st}
\begin{equation}\label{eq:transfer-st}
\begin{aligned}
 A_{T,12}R_{13}(w+z_T)
 &=A_{T,12}(D(\eta,t)_{23}-\eta r_{23}(w)),\\
 R_{13}(w+z_T)A_{T,12}
 &=(D(\eta,t)_{23}-\eta r_{23}(w))A_{T,12}.
\end{aligned}
\end{equation}
\end{lem}
\begin{proof}
Using \eqref{eq:casimir}, \eqref{eq:aut-matrix-units}
and \eqref{eq:AT-casimir}, we have
\[
 A_T=-\sum_{a,b=0}^3
 (-1)^{p_b+p_a(p_a+p_b)}E_{ba}\otimes E_{ba}.
\]
Its action on $|i,j\rangle$ is given by
\begin{align*}
 A_T|i,j\rangle
 &=-\sum_{a,b=0}^3
 (-1)^{p_b+(p_a+p_i)(p_a+p_b)}
 \delta_{ai}\delta_{aj}|b,b\rangle
 =-\delta_{ij}\sum_{b=0}^3(-1)^{p_b}|b,b\rangle.
\end{align*}
Hence $A_T=\xi\varphi$, where
\[
 \xi=-\sum_{i=0}^3(-1)^{p_i}|i,i\rangle,
 \qquad \varphi=\sum_{i=0}^3\langle i,i|.
\]
Regarding $\xi$ as a map from $\mathbb C$ to $V\otimes V$, set
\[
 \xi_{12}=\xi\otimes I_V,\qquad \varphi_{12}=\varphi\otimes I_V.
\]
Then $A_{T,12}=\xi_{12}\varphi_{12}$.

For homogeneous $X,Y\in\End(V)$ of the same parity, we have
\[
\begin{aligned}
 \varphi_{12}(\alpha(X)\otimes I_V\otimes Y)
 &=-\varphi_{12}(I_V\otimes X\otimes Y),\\
 (\alpha(X)\otimes I_V\otimes Y)\xi_{12}
 &=-(I_V\otimes X\otimes Y)\xi_{12}.
\end{aligned}
\]
Indeed, take $X=E_{ab}$ and $q=p_a+p_b\pmod2$.
By \eqref{eq:aut-matrix-units}, $\alpha(X)=-(-1)^{p_a q}E_{ba}$,
and $Y$ has parity $q$. For the first identity, we have
\begin{align*}
 \varphi_{12}(\alpha(X)\otimes I_V\otimes Y)|i,j,l\rangle
 &=-\delta_{i,a}\delta_{j,b}(-1)^{p_bq}Y|l\rangle,\\
 -\varphi_{12}(I_V\otimes X\otimes Y)|i,j,l\rangle
 &=-\delta_{i,a}\delta_{j,b}(-1)^{p_bq}Y|l\rangle.
\end{align*}
For the second identity, we have
\begin{align*}
 (\alpha(X)\otimes I_V\otimes Y)\xi_{12}|l\rangle
 &=(-1)^{p_a(1+q)}|b,a\rangle\otimes Y|l\rangle,\\
 -(I_V\otimes X\otimes Y)\xi_{12}|l\rangle
 &=(-1)^{p_b(1+q)}|b,a\rangle\otimes Y|l\rangle.
\end{align*}
Since $(p_a+p_b)(1+q)=0\pmod2$, the two expressions are equal.
This proves both identities by linearity.
Since $r$ is even, applying them to each homogeneous tensor summand
of $r(w)$ in \eqref{eq:crossing-translate} gives
\[
 \varphi_{12}r_{13}(w+z_T)=-\varphi_{12}r_{23}(w),\qquad
 r_{13}(w+z_T)\xi_{12}=-r_{23}(w)\xi_{12}.
\]
For the diagonal matrix $D(\eta,t)$, we have by \eqref{eq:D}
\begin{align*}
 \varphi_{12}D(\eta,t)_{13}|i,j,l\rangle
 &=\delta_{ij}d_{il}(\eta,t)|l\rangle,\\
 \varphi_{12}D(\eta,t)_{23}|i,j,l\rangle
 &=\delta_{ij}d_{jl}(\eta,t)|l\rangle
 =\delta_{ij}d_{il}(\eta,t)|l\rangle.
\end{align*}
We also have
\begin{align*}
 D(\eta,t)_{13}\xi_{12}|l\rangle
 &=-\sum_{i=0}^3(-1)^{p_i}d_{il}(\eta,t)|i,i,l\rangle
 =D(\eta,t)_{23}\xi_{12}|l\rangle.
\end{align*}
Thus
\[
 \varphi_{12}D(\eta,t)_{13}=\varphi_{12}D(\eta,t)_{23},\qquad
 D(\eta,t)_{13}\xi_{12}=D(\eta,t)_{23}\xi_{12}.
\]
Using \eqref{eq:finite} and the above identities with
$A_{T,12}=\xi_{12}\varphi_{12}$,
we obtain \eqref{eq:transfer-st}.
\end{proof}

By Corollary~\ref{cor:unit}, we have
\begin{equation}\label{eq:quantum-inverse}
 R_{ij}(w)^{-1}=\frac{R_{ji}(-w)}{1-\eta^2B(P(w))}.
\end{equation}

We prove the following identities to show that
the residues of $F(z,w)$ vanish.
\begin{lem}\label{lem:res}
For $h=O,T$, the following identities hold:
\begin{align}
 A_{h,12}R_{13}(w+z_h)R_{23}(w)
 &=R_{23}(w)R_{13}(w+z_h)A_{h,12},\label{eq:res1}\\
 R_{12}(z_h-w)A_{h,13}R_{23}(w)
 &=R_{23}(w)A_{h,13}R_{12}(z_h-w),\label{eq:res2}\\
 R_{12}(w)R_{13}(w+z_h)A_{h,23}
 &=A_{h,23}R_{13}(w+z_h)R_{12}(w).\label{eq:res3}
\end{align}
\end{lem}
\begin{proof}
We first prove \eqref{eq:res1} for $h=O,T$.
We then prove \eqref{eq:res2} and \eqref{eq:res3}
using \eqref{eq:quantum-inverse} and \eqref{eq:res1}.

\noindent$\bullet$ The case $h=O$ in \eqref{eq:res1}.
We have $A_O=\mathsf P_g$ by \eqref{eq:casimir},
\eqref{eq:residue-Ah} and the residue
computation in the proof of Proposition~\ref{prop:classical}. Since
\[
 \mathsf P_{g,12}R_{13}(w)=R_{23}(w)\mathsf P_{g,12},
 \qquad
 \mathsf P_{g,12}R_{23}(w)=R_{13}(w)\mathsf P_{g,12},
\]
\eqref{eq:res1} follows immediately.

\noindent$\bullet$ The case $h=T$ in \eqref{eq:res1}.
By \eqref{eq:finite}, \eqref{eq:D-conditions} and the skew symmetry in
Proposition~\ref{prop:classical}, we have
\[
 R_{21}(-w)=D(\eta,t)-\eta r(w).
\]
Thus Corollary~\ref{cor:unit} gives
\[
 (D(\eta,t)-\eta r(w))R(w)=R(w)(D(\eta,t)-\eta r(w))
 =(1-\eta^2B(P(w)))I.
\]
Using Lemma~\ref{lem:transfer-st} and this identity, we obtain
\begin{align*}
 A_{T,12}R_{13}(w+z_T)R_{23}(w)
 &=A_{T,12}(D(\eta,t)_{23}-\eta r_{23}(w))R_{23}(w)\\
 &=(1-\eta^2 B(P(w))) A_{T,12},\\
 R_{23}(w)R_{13}(w+z_T)A_{T,12}
 &=R_{23}(w)(D(\eta,t)_{23}-\eta r_{23}(w))A_{T,12}\\
 &=(1-\eta^2 B(P(w))) A_{T,12}.
\end{align*}
Thus \eqref{eq:res1} holds for $h=T$.

\noindent$\bullet$ Proof of \eqref{eq:res2} and \eqref{eq:res3}.
Interchange the second and third tensor factors in \eqref{eq:res1} and replace $w$ by $-w$ to obtain
\[
 A_{h,13}R_{12}(z_h-w)R_{32}(-w)
 =R_{32}(-w)R_{12}(z_h-w)A_{h,13}.
\]
Multiplying on the left and right by $R_{32}(-w)^{-1}$ gives
\[
 R_{32}(-w)^{-1}A_{h,13}R_{12}(z_h-w)
 =R_{12}(z_h-w)A_{h,13}R_{32}(-w)^{-1}.
\]
Using \eqref{eq:quantum-inverse} and canceling the scalar factor gives \eqref{eq:res2}. Next, applying the cyclic permutation $1\mapsto2\mapsto3\mapsto1$ to \eqref{eq:res1}, we obtain
\[
 A_{h,23}R_{21}(w+z_h)R_{31}(w)
 =R_{31}(w)R_{21}(w+z_h)A_{h,23}.
\]
Multiplying on the left by $R_{21}(w+z_h)^{-1}R_{31}(w)^{-1}$ and on the right by $R_{31}(w)^{-1}R_{21}(w+z_h)^{-1}$ yields, after canceling the scalar factors,
\[
 R_{12}(-w-z_h)R_{13}(-w)A_{h,23}
 =A_{h,23}R_{13}(-w)R_{12}(-w-z_h).
\]
Replacing $w$ by $-w-z_h$ gives \eqref{eq:res3}. These identities extend meromorphically from the set where the inverses exist.
\end{proof}

Once the residues in both variables have been eliminated, $F(z,w)$
will be constant. We will show in the proof of Theorem~\ref{th:main}
that this constant matrix is diagonal by using
\eqref{eq:quantum-residual-translation} and the commutation relation in
Lemma~\ref{lem:quantum-translation}. The following identity will then
show that its diagonal entries vanish.
\begin{lem}\label{lem:quantum-transpose}
Define $Q\in\End(V)$ by $Q|i\rangle=(\sqrt{-1})^{p_i}|i\rangle$.
For the ordinary matrix transpose, we have
\[
 R(z)^{\mathsf T}=(Q\otimes Q)R(z)(Q\otimes Q)^{-1},
\]
and hence
\begin{equation*}
 F(z,w)^{\mathsf T}=-Q^{\otimes3}F(z,w)(Q^{\otimes3})^{-1}.
\end{equation*}
\end{lem}
\begin{proof}
Since $(Q\otimes Q)|i,j\rangle=(\sqrt{-1})^{p_i+p_j}|i,j\rangle$,
we have
\begin{align*}
 [(Q\otimes Q)R(z)(Q\otimes Q)^{-1}]_{i,j}^{k,l}
 &=(\sqrt{-1})^{p_k+p_l-p_i-p_j}[R(z)]_{i,j}^{k,l},\\
 [R(z)^{\mathsf T}]_{i,j}^{k,l}&=[R(z)]_{k,l}^{i,j}.
\end{align*}
We check the identity for the three types of matrix elements
in \eqref{eq:diagonalentries}--\eqref{eq:conversionentries}.

\noindent$\bullet$ Diagonal entries.

The two expressions agree since $k=i$ and $l=j$.

\noindent$\bullet$ Exchange entries.

For $(k,l)=(j,i)$, we have
$p_k+p_l-p_i-p_j=0$. By \eqref{eq:exchangeentries},
$
 [R(z)]_{j,i}^{i,j}=[R(z)]_{i,j}^{j,i}.
$

\noindent$\bullet$ Conversion entries.

For the matrix element from $|i,i\rangle$ to $|j,j\rangle$,
the factor from conjugation is
$
 (\sqrt{-1})^{2p_j-2p_i}=(-1)^{p_i+p_j}.
$
By \eqref{eq:conversionentries},
$
 [R(z)]_{j,j}^{i,i}
 =(-1)^{p_i+p_j}[R(z)]_{i,i}^{j,j}.
$
All other entries vanish on both sides. This proves
$R(z)^{\mathsf T}=(Q\otimes Q)R(z)(Q\otimes Q)^{-1}$.

Since $R_{12}(z)=R(z)\otimes I_V$ and
$R_{23}(z)=I_V\otimes R(z)$, we have
\[
 R_{ij}(z)^{\mathsf T}=Q^{\otimes3}R_{ij}(z)(Q^{\otimes3})^{-1},
 \qquad (i,j)=(1,2),(2,3).
\]
The graded permutation satisfies
$\mathsf P_{g,23}^{\mathsf T}=\mathsf P_{g,23}$ and
$[\mathsf P_{g,23},Q^{\otimes3}]=0$. Hence
\begin{align*}
 R_{13}(z)^{\mathsf T}
 &=\mathsf P_{g,23}R_{12}(z)^{\mathsf T}\mathsf P_{g,23}
 =Q^{\otimes3}\mathsf P_{g,23}R_{12}(z)\mathsf P_{g,23}
 (Q^{\otimes3})^{-1}
 =Q^{\otimes3}R_{13}(z)(Q^{\otimes3})^{-1}.
\end{align*}
Taking the transpose of \eqref{eq:quantum-residual}, we thus obtain
\begin{align*}
 F(z,w)^{\mathsf T}
 &=R_{23}(w)^{\mathsf T}R_{13}(z+w)^{\mathsf T}R_{12}(z)^{\mathsf T}-R_{12}(z)^{\mathsf T}R_{13}(z+w)^{\mathsf T}R_{23}(w)^{\mathsf T}\\
 &=Q^{\otimes3}\bigl(R_{23}(w)R_{13}(z+w)R_{12}(z)-R_{12}(z)R_{13}(z+w)R_{23}(w)\bigr)(Q^{\otimes3})^{-1}\\
 &=-Q^{\otimes3}F(z,w)(Q^{\otimes3})^{-1}.
\end{align*}
\end{proof}

\begin{proof}[Proof of Theorem~\ref{th:main}]
For fixed $w$ with $P(w)\notin H$, the residues in
\eqref{eq:quantum-residue-z} and \eqref{eq:quantum-residue-z-shift}
vanish for $h=O,T$ by \eqref{eq:res1} and \eqref{eq:res2},
respectively. The other residues vanish by \eqref{eq:quantum-residual-translation}. Thus $F(z,w)$ is a holomorphic
elliptic function of $z$ and hence is independent of $z$:
\[
 F(z,w)=G(w).
\]
To see that $G(w)$ is constant, fix $z$ with $P(z)\notin H$.
As an elliptic function of $w$, $F(z,w)$ has possible simple poles
at $w=z_h$ and $w=z_h-z$. By \eqref{eq:R-curve},
\eqref{eq:quantum-residual} and \eqref{eq:residue-Ah}, the residues are respectively
\begin{align*}
 &\eta\bigl(R_{12}(z)R_{13}(z+z_h)A_{h,23}
       -A_{h,23}R_{13}(z+z_h)R_{12}(z)\bigr),\\
 &\eta\bigl(R_{12}(z)A_{h,13}R_{23}(z_h-z)
       -R_{23}(z_h-z)A_{h,13}R_{12}(z)\bigr).
\end{align*}
For $h=O,T$, these vanish by \eqref{eq:res3} with $w=z$ and
\eqref{eq:res2} with $w=z_h-z$, respectively. The other residues vanish
by \eqref{eq:quantum-residual-translation}. Hence $G(w)$ is constant,
and $F(z,w)=F_0$ for a constant matrix $F_0$, as a meromorphic identity.

We next show that $F_0$ is diagonal.
Setting $F(z,w)=F_0$ in
\eqref{eq:quantum-residual-translation}, we obtain
\[
 F_0=U_{k,1}F_0U_{k,1}=U_{k,3}F_0U_{k,3},\qquad k\in K.
\]
Since $U_k^2=I_V$, we have
$
 [F_0,U_{k,1}]=[F_0,U_{k,3}]=0.
$
By Lemma~\ref{lem:quantum-translation},
\[
 [R_{12}(z),U_k^{\otimes3}]
 =[R_{13}(z+w),U_k^{\otimes3}]
 =[R_{23}(w),U_k^{\otimes3}]=0.
\]
Hence $[F_0,U_k^{\otimes3}]=0$ by \eqref{eq:quantum-residual}.
Using
$
 U_{k,2}=U_{k,1}U_k^{\otimes3}U_{k,3},
$
we obtain $[F_0,U_{k,2}]=0$. Thus
\[
 [F_0,U_{k,j}]=0,\qquad k\in K,\quad j=1,2,3.
\]
We use this relation for $k=2T,S$. Recall that
\[
 U_{2T}|i\rangle=(-1)^{p_i}|i\rangle,\qquad
 U_S|i\rangle=s_i|i\rangle.
\]
Write $[F_0]_{i,j,l}^{a,b,c}=\langle a,b,c|F_0|i,j,l\rangle$.
Commutation with $U_{2T,1}$ and $U_{S,1}$ gives
\begin{align*}
 \bigl((-1)^{p_a}-(-1)^{p_i}\bigr)[F_0]_{i,j,l}^{a,b,c}&=0,\\
 (s_a-s_i)[F_0]_{i,j,l}^{a,b,c}&=0.
\end{align*}
The pairs $((-1)^{p_i},s_i)$ for $i=0,1,2,3$ are respectively
$(1,1),(1,-1),(-1,1),(-1,-1)$, and hence are distinct.
Thus $[F_0]_{i,j,l}^{a,b,c}=0$ unless $a=i$.
Similarly, the commutation relations on the second and third tensor
factors give $[F_0]_{i,j,l}^{a,b,c}=0$ unless $b=j$ and $c=l$.
Thus $F_0$ is diagonal.

Finally, we show that $F_0=0$.
By Lemma~\ref{lem:quantum-transpose},
$
 F_0^{\mathsf T}=-Q^{\otimes3}F_0(Q^{\otimes3})^{-1}.
$
Since both $F_0$ and $Q^{\otimes3}$ are diagonal, this gives $F_0=-F_0$.
Hence $F_0=0$, which proves the theorem.
\end{proof}

\section{Conclusion}
Unlike the trigonometric case, where the theory of quantum
affine algebras provides a systematic method for constructing
solutions to the quantum Yang--Baxter equation,
the elliptic case is still not well understood.
We have presented an example of an elliptic $R$-matrix
and a method for analyzing the equations.
It would also be interesting to explore new methods
for constructing elliptic $R$-matrices.

\section*{Acknowledgement}
This work was partially supported by Grant-in-Aid for Scientific Research (C) 26K06839.
ChatGPT Sol 6.1 was used to explore the $R$-matrices, assist in developing mathematical ideas and proofs, and edit the English text.
The author takes full responsibility for the manuscript.

\appendix

\section{Jacobi elliptic function formulas}\label{app:jacobi}
\subsection{Addition and duplication formulas and rational expressions}
The Jacobi addition formulas
(\cite[Sec.~22.8]{DLMFJacobi}) are
\begin{equation}\label{eq:jac-add}
\begin{aligned}
 \operatorname{sn}(u+v)&=\frac{\operatorname{sn}(u)\operatorname{cn}(v)\operatorname{dn}(v)+\operatorname{sn}(v)\operatorname{cn}(u)\operatorname{dn}(u)}{\Delta(u,v)},\\
 \operatorname{cn}(u+v)&=\frac{\operatorname{cn}(u)\operatorname{cn}(v)-\operatorname{sn}(u)\operatorname{sn}(v)\operatorname{dn}(u)\operatorname{dn}(v)}{\Delta(u,v)},\\
 \operatorname{dn}(u+v)&=\frac{\operatorname{dn}(u)\operatorname{dn}(v)-(1-t^2)\operatorname{sn}(u)\operatorname{sn}(v)\operatorname{cn}(u)\operatorname{cn}(v)}{\Delta(u,v)},
\end{aligned}
\end{equation}
where
\begin{equation}\label{eq:jac-delta}
 \Delta(u,v)=1-(1-t^2)\operatorname{sn}^2(u)\operatorname{sn}^2(v).
\end{equation}

Setting $u=v=z$ in \eqref{eq:jac-add} gives the duplication formulas
\begin{equation}\label{eq:jac-dup}
\begin{aligned}
 \operatorname{sn}(2z)&=\frac{2\operatorname{sn}(z)\operatorname{cn}(z)\operatorname{dn}(z)}{1-(1-t^2)\operatorname{sn}^4(z)},\\
 \operatorname{cn}(2z)&=\frac{\operatorname{cn}^2(z)-\operatorname{sn}^2(z)\operatorname{dn}^2(z)}{1-(1-t^2)\operatorname{sn}^4(z)},\\
 \operatorname{dn}(2z)&=\frac{\operatorname{dn}^2(z)-(1-t^2)\operatorname{sn}^2(z)\operatorname{cn}^2(z)}{1-(1-t^2)\operatorname{sn}^4(z)}.
\end{aligned}
\end{equation}

Using the duplication formulas \eqref{eq:jac-dup}, we now prove the equivalence of
\eqref{eq:jacobiweights} and \eqref{eq:weights}.
By \eqref{eq:wp-sn}, \eqref{eq:spectral-uniformization},
and the differentiation formula
\[
 \frac{d}{dz}\operatorname{sn}(z)=\operatorname{cn}(z)\operatorname{dn}(z),
\]
we have
\[
 x(z)=\frac{1}{\operatorname{sn}^2(z)}-1,\qquad
 y(z)=-\frac{\operatorname{cn}(z)\operatorname{dn}(z)}{\operatorname{sn}^3(z)}.
\]
By the quadratic identities \eqref{eq:jacobi-quadratic}, we have
$x(z)+1=1/\operatorname{sn}^2(z)$ and
$x(z)+t^2=\operatorname{dn}^2(z)/\operatorname{sn}^2(z)$.

Substituting these coordinates into the numerators and denominators of \eqref{eq:weights} gives
\begin{align*}
 x(z)^2-t^2&=\frac{\operatorname{cn}^2(z)-\operatorname{sn}^2(z)\operatorname{dn}^2(z)}{\operatorname{sn}^4(z)},\\
 x(z)^2+2t^2x(z)+t^2&=\frac{\operatorname{dn}^2(z)-(1-t^2)\operatorname{sn}^2(z)\operatorname{cn}^2(z)}{\operatorname{sn}^4(z)},\\
 x(z)^2+2x(z)+t^2&=\frac{1-(1-t^2)\operatorname{sn}^4(z)}{\operatorname{sn}^4(z)}.
\end{align*}

Using $y(z)^2=W(x(z))$ and substituting \eqref{eq:jac-dup} into the expressions for $b(z),c(z),e(z)$ in \eqref{eq:weights}, we obtain
\begin{align*}
 b(z)&=-\frac{x(z)^2-t^2}{y(z)}=\frac{2\operatorname{cn}(2z)}{\operatorname{sn}(2z)},\\
 c(z)&=-\frac{x(z)^2+2x(z)+t^2}{y(z)}=\frac{2}{\operatorname{sn}(2z)},\\
 e(z)&=-\frac{x(z)^2+2t^2x(z)+t^2}{y(z)}=\frac{2\operatorname{dn}(2z)}{\operatorname{sn}(2z)},
\end{align*}
which give the three expressions in \eqref{eq:jacobiweights}. By \eqref{eq:weights}, the remaining four functions satisfy the relations \eqref{eq:weight-relations}:
\[
 a(z)=\frac{c(z)e(z)}{b(z)},\qquad
 \ell(z)=\frac{4t}{b(z)},\qquad
 m(z)=-\frac{2e(z)}{b(z)},\qquad
 n(z)=-\frac{2tc(z)}{b(z)}.
\]
Substituting the expressions for $b(z),c(z),e(z)$ into these relations gives the remaining four expressions in \eqref{eq:jacobiweights}.

\subsection{Direct verification of a matrix element of the quantum Yang--Baxter equation}
As an example of a direct proof by Jacobi addition formulas, we verify
that the matrix element $[F(z,w)]_{0,0,1}^{2,2,1}$ of the difference
in \eqref{eq:quantum-residual} vanishes.
Using the action of $R_{12}$, $R_{13}$ and $R_{23}$ in
\eqref{eq:three-factor-action} and the nonzero matrix elements in
\eqref{eq:diagonalentries}--\eqref{eq:conversionentries}, we obtain
\begin{align*}
 [F(z,w)]_{0,0,1}^{2,2,1}
 &= [R(z)]_{0,0}^{2,2}[R(z+w)]_{0,1}^{0,1}[R(w)]_{0,1}^{0,1}
 +[R(z)]_{1,1}^{2,2}[R(z+w)]_{0,0}^{1,1}[R(w)]_{0,1}^{1,0}\\
 &\quad-[R(w)]_{1,2}^{2,1}[R(z+w)]_{1,1}^{2,2}[R(z)]_{0,0}^{1,1}
 -[R(w)]_{2,1}^{2,1}[R(z+w)]_{2,1}^{2,1}[R(z)]_{0,0}^{2,2}.
\end{align*}
Substitution of \eqref{eq:diagonalentries}--\eqref{eq:conversionentries} gives
\begin{align*}
 [F(z,w)]_{0,0,1}^{2,2,1}
 &=-\eta d_0(\eta,t)^2m(z)-\eta^3n(z)\ell(z+w)b(w)\\
 &\quad+\eta^3e(w)n(z+w)\ell(z)+\eta d_2(\eta,t)^2m(z)\\
 &=\eta^3\bigl(4t^2m(z)-b(w)\ell(z+w)n(z)
 +e(w)\ell(z)n(z+w)\bigr),
\end{align*}
where we used $d_2(\eta,t)^2-d_0(\eta,t)^2=4\eta^2t^2$ from
\eqref{eq:roots}.
Set $u=2z$ and $v=2w$. Substituting \eqref{eq:jacobiweights}, we obtain
\begin{align*}
 [F(z,w)]_{0,0,1}^{2,2,1}
 &=\frac{8\eta^3t^2}{\operatorname{sn}(v)\operatorname{cn}(u)\operatorname{cn}(u+v)}
 \bigl\{-\operatorname{sn}(v)\operatorname{dn}(u)\operatorname{cn}(u+v)+\operatorname{cn}(v)\operatorname{sn}(u+v)-\operatorname{dn}(v)\operatorname{sn}(u)\bigr\}.
\end{align*}
By \eqref{eq:jacobi-quadratic} and \eqref{eq:jac-delta}, we have
\[
 \operatorname{cn}^2(v)-\Delta(u,v)
 =-\operatorname{sn}^2(v)\operatorname{dn}^2(u).
\]
Using this identity and the addition formulas \eqref{eq:jac-add}, we obtain
\begin{align*}
 &\operatorname{cn}(v)\operatorname{sn}(u+v)-\operatorname{dn}(v)\operatorname{sn}(u)\\
 &\quad=\frac{1}{\Delta(u,v)}\bigl[\operatorname{sn}(u)\operatorname{dn}(v)(\operatorname{cn}^2(v)-\Delta(u,v))
 +\operatorname{sn}(v)\operatorname{cn}(u)\operatorname{dn}(u)\operatorname{cn}(v)\bigr]\\
 &\quad=\frac{\operatorname{sn}(v)\operatorname{dn}(u)}{\Delta(u,v)}\bigl[\operatorname{cn}(u)\operatorname{cn}(v)
 -\operatorname{sn}(u)\operatorname{sn}(v)\operatorname{dn}(u)\operatorname{dn}(v)\bigr]
 =\operatorname{sn}(v)\operatorname{dn}(u)\operatorname{cn}(u+v).
\end{align*}
Hence $[F(z,w)]_{0,0,1}^{2,2,1}=0$.

\section{Trigonometric limits and free-fermion models}\label{app:trig}
For fixed $u$, as $t\to1$, we have
\[
 \operatorname{sn}(u| 1-t^2)\to\sin u,\qquad
 \operatorname{cn}(u|1-t^2)\to\cos u,\qquad
 \operatorname{dn}(u| 1-t^2)\to1,
\]
and as $t\to0$, we have
\[
 \operatorname{sn}(u| 1-t^2)\to\tanh u,\qquad
 \operatorname{cn}(u| 1-t^2)\to\operatorname{sech}u,\qquad
 \operatorname{dn}(u| 1-t^2)\to\operatorname{sech}u
\]
(see \cite[Sec.~22.5(ii)]{DLMFJacobi}).
Using \eqref{eq:jacobiweights}, we obtain the following limits,
where $u=2z$.
\begin{equation}\label{eq:trig-weights}
\begin{array}{c|cc}
\text{Function} & t\to0 & t\to1\\\hline
a(z) & 2\coth u & 2/(\sin u\cos u)\\
b(z) & 2/\sinh u & 2\cot u\\
c(z) & 2\coth u & 2/\sin u\\
e(z) & 2/\sinh u & 2/\sin u\\
\ell(z) & 0 & 2\tan u\\
m(z) & -2 & -2/\cos u\\
n(z) & 0 & -2/\cos u
\end{array}
\end{equation}
At $t=0$ and $t=1$, the elliptic curve \eqref{eq:curve} degenerates
to the nodal curves $y^2=x^2(x+1)$ and $y^2=x(x+1)^2$,
respectively. The limits of $R(z;\eta,t)$ are obtained by
substituting the functions in \eqref{eq:trig-weights} and the limits of \eqref{eq:roots}
into \eqref{eq:diagonalentries}--\eqref{eq:conversionentries}.
They satisfy the graded quantum Yang--Baxter equation by
Theorem~\ref{th:main}. For $t=0$, the matrix has 32 nonzero
matrix elements for generic $z$ and $\eta$.

To compare with the ordinary vertex models, define
$\Rord(z;\eta,t)$ by
\begin{equation}\label{eq:ordinary-components}
 [\Rord(z;\eta,t)]_{i,j}^{k,l}=(-1)^{p_kp_l}[R(z;\eta,t)]_{i,j}^{k,l}.
\end{equation}
Let $\mathsf P$ be the ordinary permutation on $V\otimes V$.
Since $\mathsf P\Rord(z;\eta,t)=\mathsf P_gR(z;\eta,t)$,
the braid form of the graded Yang--Baxter equation for $R(z;\eta,t)$
implies the ordinary Yang--Baxter equation for $\Rord(z;\eta,t)$.

For $i=0,1$, let
$
 W_i=\operatorname{span}\{|i\rangle,|i+2\rangle\}\subset V.
$
In the limit $t\to0$, the weights $\ell(z)$ and $n(z)$ vanish by
\eqref{eq:trig-weights}, so $W_i\otimes W_i$ is invariant under
$\Rord(z;\eta,0)$ by \eqref{eq:conversionentries} and \eqref{eq:ordinary-components}.
On the ordered basis $|i,i\rangle,|i,i+2\rangle,|i+2,i\rangle,|i+2,i+2\rangle$,
using \eqref{eq:diagonalentries}--\eqref{eq:conversionentries},
\eqref{eq:trig-weights} and \eqref{eq:ordinary-components}, we obtain
\begin{equation}\label{eq:Fblock}
 \setlength{\arraycolsep}{3pt}
 \left.\Rord(z;\eta,0)\right|_{W_i\otimes W_i}
 =\begin{pmatrix}
 d_0(\eta,0)+2\eta\coth(2z)&0&0&-2\eta\\
 0&d_1(\eta,0)&2\eta\coth(2z)&0\\
 0&2\eta\coth(2z)&d_1(\eta,0)&0\\
 -2\eta&0&0&-d_0(\eta,0)+2\eta\coth(2z)
 \end{pmatrix}.
\end{equation}
This matrix satisfies the ordinary Yang--Baxter equation.
The free-fermion condition for an eight-vertex matrix is
$
 A_+A_-+B_+B_-=C_+C_-+D_+D_-,
$
where the entries of the matrix are ordered as
\[
 \begin{pmatrix}
 A_+&0&0&D_+\\
 0&B_+&C_+&0\\
 0&C_-&B_-&0\\
 D_-&0&0&A_-
 \end{pmatrix}.
\]
For \eqref{eq:Fblock}, the condition follows from
\begin{align*}
 4\eta^2\coth^2(2z)-d_0(\eta,0)^2+d_1(\eta,0)^2
 =4\eta^2\coth^2(2z)+4\eta^2,
\end{align*}
where we used $d_1(\eta,0)^2-d_0(\eta,0)^2=4\eta^2$ from \eqref{eq:roots}.

Let $G=\operatorname{diag}(1,\sqrt{-1})$ on $W_i$ with respect
to the basis $|i\rangle,|i+2\rangle$. Putting
\[
 v=2z,\qquad
 \sin\theta=\frac{2\eta}{d_1(\eta,0)},\qquad
 \cos\theta=\frac{d_0(\eta,0)}{d_1(\eta,0)},
\]
we obtain, for generic $\eta$,
\begin{equation*}
\begin{aligned}
 &\frac{(G\otimes G)\left.\Rord(z;\eta,0)\right|_{W_i\otimes W_i}
 (G^{-1}\otimes G^{-1})}{2\eta\coth(2z)}\\
 &\qquad=\begin{pmatrix}
 1+\cot\theta\tanh v&0&0&\tanh v\\
 0&\dfrac{\tanh v}{\sin\theta}&1&0\\
 0&1&\dfrac{\tanh v}{\sin\theta}&0\\
 \tanh v&0&0&1-\cot\theta\tanh v
 \end{pmatrix}.
\end{aligned}
\end{equation*}
This is the $k\to1$ limit of the elliptic free-fermion eight-vertex
$R$-matrix (\cite[Eqs.~(2.10)--(2.14)]{DLFF}, with exchange weights
normalized to one), where $k$ is the elliptic modulus.

At $t=0$, the subspace
$ (W_0\otimes W_1)\oplus(W_1\otimes W_0)$
is also invariant under $\Rord(z;\eta,0)$.
By \eqref{eq:diagonalentries}, \eqref{eq:exchangeentries},
\eqref{eq:trig-weights} and \eqref{eq:ordinary-components}, the restriction of $\Rord(z;\eta,0)$ to each subspace spanned by
$|i,j\rangle,|j,i\rangle$ with $(i,j)=(0,1),\ (0,3),\ (1,2),\ (2,3)$
is
\[
 \begin{pmatrix}
 \lambda(\eta)&2\eta/\sinh(2z)\\
 2\eta/\sinh(2z)&\lambda(\eta)
 \end{pmatrix},
\]
where $\lambda(\eta)$ is respectively $d_0(\eta,0)$,
$d_2(\eta,0)$, $d_2(\eta,0)$ and $-d_0(\eta,0)$.

We next consider $t=1$ with $d_1(\eta,1)=d_2(\eta,1)=1$.
By \eqref{eq:trig-weights}, the limiting weights satisfy $a(z)=b(z)+\ell(z)$,
$c(z)=e(z)$ and $m(z)=n(z)$. We introduce the basis vectors
\[
 |B_\pm\rangle=|0\rangle\pm\sqrt{-1}|1\rangle,\qquad
 |F_\pm\rangle=|2\rangle\pm\sqrt{-1}|3\rangle.
\]
For $\epsilon,\delta\in\{+,-\}$, let
$X_{\epsilon,\delta}=\operatorname{span}\{|B_\epsilon\rangle,
|F_\delta\rangle\}\subset V$.
For example, $|B_+,B_+\rangle=|0,0\rangle-|1,1\rangle
+\sqrt{-1}(|0,1\rangle+|1,0\rangle)$. Using
\eqref{eq:diagonalentries}--\eqref{eq:conversionentries},
\eqref{eq:trig-weights} and \eqref{eq:ordinary-components}, we obtain
\begin{align*}
 \Rord(z;\eta,1)(|0,0\rangle-|1,1\rangle)
 &=\bigl(d_0(\eta,1)+2\eta\cot(2z)\bigr)
   (|0,0\rangle-|1,1\rangle),\\
 \Rord(z;\eta,1)(|0,1\rangle+|1,0\rangle)
 &=\bigl(d_0(\eta,1)+2\eta\cot(2z)\bigr)
   (|0,1\rangle+|1,0\rangle).
\end{align*}
The conversion terms in the first equation cancel since the limiting
weights $m(z)$ and $n(z)$ are equal.
The calculation for $|B_-,B_-\rangle$ is similar, as are the
calculations for $|F_\delta,F_\delta\rangle$.
For the mixed states, we have
\begin{align*}
 \Rord(z;\eta,1)|B_\epsilon,F_\delta\rangle
 &=|B_\epsilon,F_\delta\rangle
   +\frac{2\eta}{\sin(2z)}|F_\delta,B_\epsilon\rangle,\\
 \Rord(z;\eta,1)|F_\delta,B_\epsilon\rangle
 &=|F_\delta,B_\epsilon\rangle
   +\frac{2\eta}{\sin(2z)}|B_\epsilon,F_\delta\rangle.
\end{align*}
Hence $X_{\epsilon,\delta}\otimes X_{\epsilon,\delta}$ is invariant
under $\Rord(z;\eta,1)$.
On the ordered basis $|B_\epsilon,B_\epsilon\rangle$,
$|B_\epsilon,F_\delta\rangle$, $|F_\delta,B_\epsilon\rangle$,
$|F_\delta,F_\delta\rangle$, the restriction is
\begin{equation}\label{eq:six-vertex-restriction}
 \setlength{\arraycolsep}{3pt}
 \left.\Rord(z;\eta,1)\right|_{X_{\epsilon,\delta}\otimes X_{\epsilon,\delta}}
 =\begin{pmatrix}
 d_0(\eta,1)+2\eta\cot(2z)&0&0&0\\
 0&1&2\eta/\sin(2z)&0\\
 0&2\eta/\sin(2z)&1&0\\
 0&0&0&-d_0(\eta,1)+2\eta\cot(2z)
 \end{pmatrix}.
\end{equation}
This is a six-vertex $R$-matrix satisfying the free-fermion condition,
since $d_0(\eta,1)^2=1-4\eta^2$ from \eqref{eq:roots} gives
\[
 4\eta^2\cot^2(2z)-d_0(\eta,1)^2+1=\frac{4\eta^2}{\sin^2(2z)}.
\]

In the basis $|B_+\rangle,|B_-\rangle,|F_+\rangle,|F_-\rangle$ of $V$,
$\Rord(z;\eta,1)$ has four one-dimensional blocks on
$|B_\epsilon,B_\epsilon\rangle$ and $|F_\delta,F_\delta\rangle$,
and four two-dimensional blocks on
$|B_\epsilon,F_\delta\rangle,|F_\delta,B_\epsilon\rangle$,
whose entries are given by \eqref{eq:six-vertex-restriction}.
Using \eqref{eq:diagonalentries}--\eqref{eq:conversionentries},
\eqref{eq:trig-weights} and \eqref{eq:ordinary-components}, we obtain the
remaining four-dimensional block on the ordered basis
$|B_+,B_-\rangle,|B_-,B_+\rangle,|F_+,F_-\rangle,|F_-,F_+\rangle$:
\begin{equation}\label{eq:four-dimensional-trig-block}
 \setlength{\arraycolsep}{2pt}
 \begin{pmatrix}
 d_0(\eta,1)+2\eta\tan(2z)&\frac{2\eta}{\sin(2z)\cos(2z)}&-\frac{2\eta}{\cos(2z)}&-\frac{2\eta}{\cos(2z)}\\[3pt]
 \frac{2\eta}{\sin(2z)\cos(2z)}&d_0(\eta,1)+2\eta\tan(2z)&-\frac{2\eta}{\cos(2z)}&-\frac{2\eta}{\cos(2z)}\\[3pt]
 -\frac{2\eta}{\cos(2z)}&-\frac{2\eta}{\cos(2z)}&-d_0(\eta,1)+2\eta\tan(2z)&\frac{2\eta}{\sin(2z)\cos(2z)}\\[3pt]
 -\frac{2\eta}{\cos(2z)}&-\frac{2\eta}{\cos(2z)}&\frac{2\eta}{\sin(2z)\cos(2z)}&-d_0(\eta,1)+2\eta\tan(2z)
 \end{pmatrix}.
\end{equation}
Thus $\Rord(z;\eta,1)$ has 36 generically nonzero matrix elements
in this basis.

We next compare our $R$-matrix with that of Beisert and Koroteev
\cite{BK}. Consider the block of $\Rord(z;\eta,t)$ from
$V_{\bar0}\otimes V_{\bar0}$ to $V_{\bar1}\otimes V_{\bar1}$.
By \eqref{eq:conversionentries} and \eqref{eq:ordinary-components},
its only possibly nonzero entries are those with input
$|0,0\rangle,|1,1\rangle$ and output $|2,2\rangle,|3,3\rangle$,
given by
\[
 \eta\begin{pmatrix}m(z)&n(z)\\ n(z)&m(z)\end{pmatrix}.
\]
By \eqref{eq:weight-relations}, the determinant of this $2\times2$
submatrix is
\begin{align*}
 \eta^2\bigl(m(z)^2-n(z)^2\bigr)
 &=\frac{4\eta^2}{b(z)^2}\bigl(e(z)^2-t^2c(z)^2\bigr)
 =4\eta^2(1-t^2).
\end{align*}
Hence the conversion block has rank two for $t^2\ne1$ and $\eta\ne0$.
For the ordinary matrix obtained from the Beisert--Koroteev $R$-matrix
by the sign change in \eqref{eq:ordinary-components}, the corresponding
nonzero part is, in their notation \cite[Table~1]{BK},
\[
 \frac{C_{12}}{q+q^{-1}}\begin{pmatrix}-1&q\\ q^{-1}&-1\end{pmatrix},
\]
with input $|\phi^1\phi^2\rangle,|\phi^2\phi^1\rangle$ and output
$|\psi^1\psi^2\rangle,|\psi^2\psi^1\rangle$, where $\phi^a$ and $\psi^a$
are the even and odd basis vectors, respectively.
This block has rank at most one.
Hence the two $R$-matrices are not equivalent under
parity-preserving local gauge transformations.

For $t=1$ and $\eta\ne0$, the conversion block has rank one.
We show that a special case of $\Rord(z;\eta,1)$
coincides with a limit of the Beisert--Koroteev
$R$-matrix up to a scalar factor. In their notation, we take $q\to-1$
first and then $g\to\infty$, where $g$ is the coupling constant.
We consider the component $x_j^+x_j^-=1$
of the limiting curve \cite[Eq.~(2.61)]{BK}
and take
\[
 x_j^+\to\tanh v_j,\qquad x_j^-\to\coth v_j,\qquad j=1,2,
\]
where $v_1,v_2$ are the two spectral parameters. Using \cite[Eqs.~(2.62), (2.64)]{BK}, we choose the square
roots and the fermion normalization so that
\[
 q^{1/2}\to\sqrt{-1},\quad q^{C_j}\to\sqrt{-1},\quad
 U_j\to-\sqrt{-1}\tanh v_j,\quad
 \gamma_j\to\sqrt{-1}\operatorname{sech}v_j,
\]
with $\alpha=1$ and scalar normalization $R^0_{12}=1$ in \cite{BK}.
Substitution into \cite[Table~2]{BK} gives the limiting coefficients
\begin{equation}\label{eq:BK-limit-coefficients}
\begin{gathered}
 A_{12}=D_{12}=-1,\qquad
 B_{12}=E_{12}=-1+2\tanh^2(v_2-v_1),\\
 C_{12}=F_{12}=2\sqrt{-1}\tanh(v_2-v_1)\operatorname{sech}(v_2-v_1),\\
 G_{12}=L_{12}=-\sqrt{-1}\tanh(v_2-v_1),\qquad
 H_{12}=K_{12}=-\operatorname{sech}(v_2-v_1).
\end{gathered}
\end{equation}
Let $\widetilde R_{\rm BK}(x_1^\pm,x_2^\pm;q,g)$ denote the ordinary
matrix in the above normalization obtained by the sign change in
\eqref{eq:ordinary-components} from \cite[Table~1]{BK}.
Identifying its even and odd basis vectors with $|B_+\rangle,|B_-\rangle$
and $|F_+\rangle,|F_-\rangle$, respectively, and comparing
\eqref{eq:six-vertex-restriction} and \eqref{eq:four-dimensional-trig-block}
with the matrix obtained from \eqref{eq:BK-limit-coefficients} and
\cite[Table~1]{BK}, we obtain
\[
 \lim_{g\to\infty}\lim_{q\to-1}\widetilde R_{\rm BK}(x_1^\pm,x_2^\pm;q,g)
 =-\sqrt{-1}\tanh(v_2-v_1)
 \Rord\left(\frac{\sqrt{-1}(v_2-v_1)}{2};\frac12,1\right),
\]
where $d_0(1/2,1)=0$ and $d_1(1/2,1)=d_2(1/2,1)=1$.

\end{document}